\documentclass[aps,prl,reprint,floatfix,superscriptaddress,nofootinbib,longbibliography]{revtex4-2}
\usepackage[T1]{fontenc}
\usepackage{amsmath,amssymb,slashed,microtype,xcolor}
\usepackage{tikz,capt-of}
\usetikzlibrary{decorations.pathmorphing}
\usepackage[colorlinks=true,allcolors=blue!55!black]{hyperref}
\hypersetup{pdftitle={Gravity as a Color Detector: Quantum Walks and the Completeness Hypothesis},pdfauthor={Laurentiu Rodina}}
\newcommand{\SU}{\mathrm{SU}}
\newcommand{\id}{\mathbf 1}
\DeclareMathOperator{\Tr}{Tr}
\begin{document}
\title{Gravity as a Color Detector: Quantum Walks and the Completeness Hypothesis}
\author{Laurentiu Rodina}
\affiliation{Beijing Institute of Mathematical Sciences and Applications, Beijing 101408, China}
\date{December 15, 2026}

\begin{abstract}
We show that in weakly coupled gravity a finite set of
suitably charged particles forces a nearly complete spectrum
of charge representations. For every compact connected simple
gauge group, at least $314/315$ ($99.68\%$) of the allowed
representations must occur asymptotically on individual
massive particles. For $\SU(2)$
a single suitably chosen particle is sufficient to reach $99.68\%$, while for
$\SU(3)$ two are enough to reach $100\%$ asymptotically.
We use the graviton as a color detector, varying the
incoming colors to select different representations
whose contributions must reproduce the same graviton
pole. We show that this problem can be formulated in the language of quantum information theory. The direct and crossed channels behave as two classical random walks with identical spread but opposite drift. Combining them through crossing symmetry cancels their common spread, giving rise to a quantum walk on a ring. One particle's isospin sets the walk time, allowing us to isolate proposed gaps by destructive interference. We assume
tree-level unitarity, crossing, analyticity and
twice-subtracted dispersion relations valid under angular
averaging in five or more dimensions. In four dimensions we
give two alternative conditions on forward scattering, either
of which is sufficient for the same bounds.
\end{abstract}
\maketitle
\setcounter{secnumdepth}{2}

A central question in fundamental physics is how much of the particle spectrum and its interactions we can determine from consistency alone. This question is particularly interesting in theories with gravity, where every particle interacts with every other particle regardless of their microscopic origin.

Here we ask how far this universal interaction takes us toward the charge completeness hypothesis, which requires a physical state in every irreducible representation allowed by the gauge group~\cite{PolchinskiCompleteness,BanksSeiberg}. Motivated by string theory and black-hole physics, completeness is one of the central swampland conjectures, which aim to identify the low-energy theories compatible with quantum gravity~\cite{VafaSwampland,WeakGravity,SublatticeWGC,WGCReview}. Later work related completeness to the absence of global symmetries~\cite{DiscreteCompleteness,NoninvertibleCompleteness} and proved it holographically in anti-de Sitter space~\cite{HarlowOoguri}.

To determine what gravity alone requires in flat space, we seek a proof independent of any microscopic model. We use the $S$-matrix bootstrap~\cite{ZamolodchikovFactorized,BootstrapIII,AnalyticToolkit,WhereString}, which has yielded rigorous bounds on low-energy interactions~\cite{AdamsPositivity,ScalarMoments,EFThedron,GravityNonprojective,DeprojectingEFThedron,Rodina:2026eji} and on the spins and masses of heavy particles~\cite{IntoEFThedron,BermanSequential,SpinMass}. We assume tree-level unitarity, analyticity, crossing and high-energy growth compatible with twice-subtracted dispersion relations, including under angular averaging~\cite{CHMRS,HaringRegge}.

Remarkably, we find that for every compact connected simple gauge group a suitable finite set of particles forces at least $314/315$ of all allowed representations to be occupied asymptotically (Table~\ref{tab:one-seed-density}). For $\SU(2)$ one suitably charged particle is sufficient, and gravity also constrains the pattern of gaps. For $\SU(3)$ two particles are sufficient for the occupied fraction to tend to $100\%$. We include \texttt{DensityChecks.py} as ancillary material to verify the finite calculations behind the bounds in Table~\ref{tab:one-seed-density}.

\begin{table}[!t]
\caption{Lower bounds on the asymptotic fraction of allowed representations. Bold numbers give multiplet dimensions. Note that, since this is an asymptotic density, gaps may still occur even at $100\%$, but with vanishing frequency.}
\label{tab:one-seed-density}
\centering
\setlength{\tabcolsep}{3pt}
\begin{tabular}{@{}lcr@{}}
\hline\hline
Group & Starting particles & Lower bound\\ \hline
$\SU(3)$ & $\mathbf3,\ \mathbf{10}$ & $100\%$\\
$\mathrm{PSU}(3)$ & any except $\mathbf1,\mathbf8$ & $100\%$\\
$\SU(4)$ & $\mathbf4,\ \mathbf6$ & $99.997\%$\\
$G_2$ & any except $\mathbf1,\mathbf7$ & $99.993\%$\\
$E_8$ & any nontrivial & $99.894\%$\\
$F_4$ & any nontrivial & $99.894\%$\\
$\SU(2)$ & half-integer $j\ge5/2$ & $99.682\%$\\
\hline
\shortstack[l]{Any compact connected\\simple group} &
\shortstack{Finite set as in\\Sec.~\ref{sec:other-groups}} & $99.682\%$\\
\hline\hline
\end{tabular}
\end{table}

Our argument uses gravity as a \emph{color detector}, building on the initial observation that when scattering massless scalars a neutral graviton can constrain allowed charges~\cite{Hillman}. 

Later work led to proofs of
Cartan charge completeness~\cite{Calisto2025} and,
under an additional high-energy assumption,
representation completeness~\cite{Calisto2026}.
Neither argument exploited unitarity. Ref.~\cite{HalfCompleteness} subsequently constructed
an explicit counterexample to this additional
assumption, while showing that positivity of pole
residues alone, combined with crossing, already
implies ``half-completeness'' for $\SU(2)$.
A more surgical smearing of the graviton dispersion
relation further revealed that each missing isospin
imposes an infinite sequence of constraints on the
higher-spin spectrum~\cite{MassWindow}.

Here we systematically exploit unitarity by combining
this smearing procedure with repeated scattering of
particles of arbitrary mass and spin. We uncover a
surprisingly rigid structure governing the frequency
and arrangement of gaps, bringing us remarkably close
to representation completeness using only standard
$S$-matrix assumptions.

We develop a method of \emph{color spectroscopy} to rule out proposed gaps.  We set up different scattering experiments,
tuning the incoming colors and charges to amplify production of precisely the isospins we assume are missing. This is enough to show the remaining non-amplified isospins can no longer reproduce the graviton pole, implying the gaps must in fact be occupied.

Interestingly, the amplification of different isospins
follows the familiar statistical pattern found in a classical random walk. We show that the direct and crossed channels correspond
to two such walks with opposite drift. Combining them
through crossing symmetry eliminates their common
spread, giving rise to a unitary evolution known in
quantum information theory as a \emph{quantum walk}.
For regularly spaced gaps, this walk takes place on a
ring~\cite{FarhiGutmann,GodsilTransfer,OrientedCycle}.
By tuning the incoming isospin we control the
``walk time'', allowing us to isolate proposed gaps
by destructive interference.

Our bounds hold in $D\ge5$ and extend to $D=4$ under either of two additional conditions on forward scattering.

We also make a curious observation concerning the
Standard Model. Among all compact simple Lie algebras,
we find only nine nontrivial irreducible representations
whose presence alone does not force an infinite spectrum
under the graviton sum rule. Remarkably, these include
all five nontrivial color and weak-isospin representations
of elementary Standard Model fields.\footnote{For this
observation we set aside confinement and electroweak
symmetry breaking issues. See also Ref.~\cite{Calisto2025}
for a related discussion.}

\section{The graviton as a color detector}\label{sec:graviton}

An $\SU(2)$ multiplet of isospin $j$ contains the $2j+1$ charges $-j,-j+1,\ldots,j$ along a chosen axis. We consider massive particles $A,B$ of integer isospins $a,b$, with $1\le b\le a$. We compare elastic scattering of $A$ from $B$ and from its antiparticle $\bar B$,
\[
 AB\to AB,\qquad A\bar B\to A\bar B .
\]
In each collision the particle species are unchanged. We keep $A$ at maximal charge $a$ and vary the charge $m$ of $B$ along the same axis.

The pair has charge $a+m$ but can have several total isospins $I$. Writing each state as $|{\rm isospin},{\rm charge}\rangle$, we expand the incoming state as
\begin{equation}
 |\psi_m\rangle=|a,a\rangle\otimes|b,m\rangle
       =\sum_I C_I(m)|I,a+m\rangle ,
 \label{eq:pair-state}
\end{equation}
where the Clebsch--Gordan coefficients $C_I(m)$ are fixed by isospin addition and $a-b\le I\le a+b$. If $P_I^s$ projects onto isospin $I$, the probability of measuring $I$ in this pair is
\begin{equation}
 p_I(m)=\langle\psi_m|P_I^s|\psi_m\rangle=|C_I(m)|^2 .
 \label{eq:projector-probability}
\end{equation}
This probability can be positive even if no single particle carries $I$. To test for such a particle we look for its pole in the scattering amplitude.

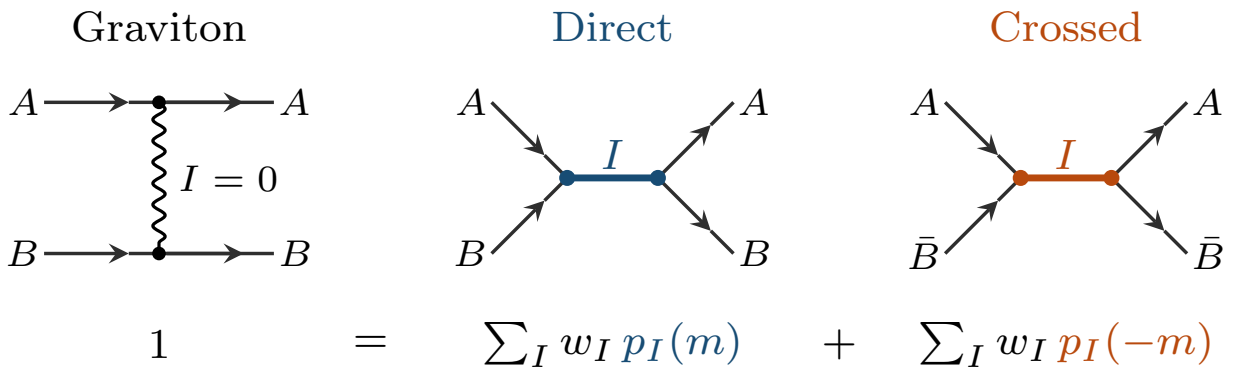
\begin{figure}[tb]
\centering
\begin{tikzpicture}[x=1mm,y=1mm,font=\footnotesize,>=stealth]
  \definecolor{directblue}{RGB}{23,76,116}
  \definecolor{crossorange}{RGB}{184,73,13}
  \tikzset{leg/.style={black!82,line width=.65pt},
           ext/.style={inner sep=.65pt,font=\scriptsize}}
  \node at (11,23) {Graviton};
  \node[directblue] at (41,23) {Direct};
  \node[crossorange] at (71,23) {Crossed};
  \foreach \y/\state in {18/A,8/B}{
    \node[ext,anchor=east] at (3.4,\y) {$\state$};
    \node[ext,anchor=west] at (18.6,\y) {$\state$};
    \draw[leg,->] (3.4,\y)--(9,\y);
    \draw[leg] (9,\y)--(18.6,\y);
    \draw[leg,->] (11.5,\y)--(16.6,\y);
    \fill (11,\y) circle[radius=.45mm];
  }
  \draw[decorate,decoration={snake,amplitude=1.15pt,segment length=4pt},
        line width=.6pt] (11,18)--(11,8);
  \node[ext,anchor=west] at (12,13) {$I=0$};

  \foreach \x/\state/\col in {41/B/directblue,71/{\bar B}/crossorange}{
    \begin{scope}[shift={(\x,13)}]
      \foreach \y/\lab in {5/A,-5/{\state}}{
        \node[ext,anchor=east] at (-8,\y) {$\lab$};
        \node[ext,anchor=west] at (8,\y) {$\lab$};
        \draw[leg,->] (-8,\y)--(-4.5,{.3*\y});
        \draw[leg] (-4.5,{.3*\y})--(-3,0);
        \draw[leg,->] (3,0)--(6.5,{.7*\y});
        \draw[leg] (6.5,{.7*\y})--(8,\y);
      }
      \draw[\col,line width=1.3pt] (-3,0)--(3,0);
      \node[\col,above,inner sep=1.5pt] at (0,0) {$I$};
      \foreach \p in {-3,3} \fill[\col] (\p,0) circle[radius=.53mm];
    \end{scope}
  }
  \node at (11,2) {$1$};
  \node at (25,2) {$=$};
  \node at (41,2) {$\sum_I w_I\,\textcolor{directblue}{p_I(m)}$};
  \node at (56,2) {$+$};
  \node at (71,2) {$\sum_I w_I\,\textcolor{crossorange}{p_I(-m)}$};
\end{tikzpicture}
\caption{\textbf{The graviton sum rule.}
The direct and crossed sums must add to
one for every charge $m$. Each colored line stands for all
massive particles of isospin $I$ in that channel.}
\label{fig:pole-sum}
\end{figure}

\paragraph{The graviton sum rule.}
We begin with scalars of masses $M_A,M_B$. We assume tree-level factorization, finitely many masses below any finite energy, and finitely many spins at each mass. Since $B$ and $\bar B$ carry equivalent isospins, we write both amplitudes in the same color basis and denote their mean by $\mathcal A$.

At fixed momentum transfer $t<0$, crossing interchanges the squared collision energies $s,u$ and reverses $z=(s-u)/2$. The universal graviton pole enters at order $z^2$, precisely the first coefficient fixed by a twice-subtracted dispersion relation. After removing finitely many low poles as in the End Matter, we integrate $\mathcal A/z^3$ around the origin. Assuming the large contour vanishes, as it does for growth slower than $|z|^2$ away from poles~\cite{HaringRegge}, the residues give~\cite{CHMRS,Hillman,HaringPole}
\begin{equation}
\begin{aligned}
 \tfrac12\partial_z^2\mathcal A(0,t)
 &=\frac{8\pi G_N}{-t}\,\id+\mathcal{O}(t^0)\\
 &=\sum_{\nu,I}\frac{r_{\nu I}G_\nu(t)}{D_\nu(t)^3}
                    (P_I^s+P_I^u).
\end{aligned}
 \label{eq:disp}
\end{equation}
Here $G_N$ is Newton's constant and $\id$ preserves the color on each line. The tensor $P_I^u$ is the isospin projector for $A\bar B$ crossed back to $AB$ by interchanging the two $B$ indices and conjugating their colors~\cite{SymmetrySumRules}. Averaging the two reactions gives $P_I^s$ and $P_I^u$ the same coefficient.

For each intermediate particle $\nu$ of mass $M_\nu$ and isospin $I$, unitarity gives a nonnegative mean squared production coupling $r_{\nu I}$ in the two channels. The spin is fixed by the angular polynomial $G_\nu(t)$. The factor $D_\nu^{-3}$ comes from expanding $1/(D_\nu\mp z)$ to quadratic order, where $D_\nu=M_\nu^2-M_A^2-M_B^2+t/2$.

Our strategy is to show that if certain isospins are
missing, reproducing the graviton pole requires some
of the remaining isospins to contribute with negative
weights. To turn this into a contradiction, we therefore
need to establish positivity separately for each isospin.

Although unitarity guarantees $r_{\nu I}\ge0$, the
angular polynomial $G_\nu(t)$ can change sign at finite
transfer, while at $t=0$ the graviton pole diverges.
We overcome both difficulties by a surgical smearing
over small momentum transfers $t=-q^2$, with
$0<q<Q$~\cite{CHMRS,HaringPole,SamplingGraviton,MassWindow}.
The averaging profile in Eq.~\eqref{eq:packet} gives
$1/q^2$ unit weight, suppresses regular terms as $Q^2$
and makes every retained pole contribution nonnegative,
independently of its mass and spin.

We sum over all masses and spins at fixed $I$ before narrowing the average. Dividing by the graviton residue gives the total weight $w_I$ of that isospin,
\begin{equation}
\begin{aligned}
 w_I&=\lim_{n\to\infty}\frac{1}{8\pi G_N}
  \sum_\nu\left\langle\frac{r_{\nu I}G_\nu(t)}{D_\nu(t)^3}\right\rangle_{Q_n}\ge0,\\
 \id&=\sum_I w_I(P_I^s+P_I^u).
\end{aligned}
 \label{eq:color}
\end{equation}
The trace bound~\eqref{em:trace} lets us choose widths $Q_n\to0$ for which all weights converge. Crossing maps $|b,m\rangle$ to charge $-m$, so the crossed expectation is $p_I(-m)$. Using Eq.~\eqref{eq:projector-probability} we obtain
\begin{equation}
 \boxed{\displaystyle\sum_I w_I[p_I(m)+p_I(-m)]=1 .}
 \label{eq:charge}
\end{equation}
The probabilities $p_I(\pm m)$ change with the incoming charge $m$, while the weights $w_I$ are common to every experiment with the same particles. An absent isospin has $w_I=0$. A positive $w_I$ requires particles in that representation of unbounded mass and spin in $D\ge5$ (Appendix~\ref{app:spin-tower}).

To repeat the test with a newly required particle, we must allow arbitrary spin. In Appendix~\ref{app:spin-kernel} we construct a polarization average that preserves positivity in both channels for massive bosons and fermions.

\section{One particle forces unbounded isospin}
\label{sec:next}
We show that a particle of integer isospin $a\ge4$ requires a particle of still higher isospin. We set $b=a$ by scattering it from itself and its antiparticle. If no higher isospin occurs, Eq.~\eqref{eq:color} fixes all the weights uniquely~\cite{HalfCompleteness}. We will show that whenever the isospin spectrum is finite, one weight is always negative, contradicting positivity.

At $m=0$ both direct and crossed channels carry charge $a$, so only isospin $a$ can be produced. At $m=1$ the direct charge $a+1$ is too high by our assumption, while the crossed charge $a-1$ allows isospins $a-1$ and $a$. Equation~\eqref{eq:charge} therefore requires
\begin{equation}
 \begin{aligned}
  m=0:\quad &2w_a p_a(0)=1,\\
  m=1:\quad &w_a p_a(-1)+w_{a-1}p_{a-1}(-1)=1 .
 \end{aligned}
 \label{eq:two-colors}
\end{equation}
The first equation fixes how much isospin $a$ contributes to the second once we know $p_a(-1)/p_a(0)$. To find this ratio we apply the total raising operator $J_+=J_+^{(A)}+J_+^{(B)}$ to Eq.~\eqref{eq:pair-state}. We keep $b$ general since we will use the same relation to test gaps. On a state of isospin $j$ and charge $q$,
\[
 J_+|j,q\rangle=\sqrt{j(j+1)-q(q+1)}\,|j,q+1\rangle .
\]
In the product state only the second charge can rise, since the first is already maximal. In the sum the total charge rises from $a+m$ to $a+m+1$ at fixed $I$. Equating the squared coefficients gives
\begin{equation}
\begin{aligned}
 &[b(b+1)-m(m+1)]\,p_I(m+1)\\
 &\quad=[I(I+1)-(a+m)(a+m+1)]\,p_I(m).
\end{aligned}
 \label{eq:ladder}
\end{equation}
For $I=a$ and $m=-1$ this gives
\begin{equation}
 \frac{p_a(-1)}{p_a(0)}=\frac{b(b+1)}{2a}\equiv\lambda_{ab}.
 \label{eq:lambda-ab}
\end{equation}
Setting $b=a$ in this ratio and combining the two lines of Eq.~\eqref{eq:two-colors} leaves
\[
 w_{a-1}p_{a-1}(-1)=1-\frac{a+1}{4}.
\]
For $a\ge4$ this contradicts positivity, so some $a<I\le2a$ must occur. Repeating the test with each new particle, whatever its mass or spin, forces unbounded integer isospin.

\section{From isospin addition to a quantum walk}
\label{sec:walk}

An unbounded spectrum could still skip almost every isospin. To test for several missing isospins at once, we choose $b$ so that they all contribute appreciably to the sum rule if present. We show that combining experiments at different charges $m$ gives a quantum walk. At zero walk time it constrains the spacing of nearby gaps, and at positive times it lets us test each spacing by interference.

\subsection{Isospin addition as a classical random walk}

With the first charge fixed at its maximum $a$,
the direct and crossed pairs carry charges $a+m$
and $a-m$. We write their total isospins as
\[
 I=a\pm m+k,\qquad 0\le k\le b\mp m ,
\]
where $k$ counts steps above the minimum allowed
isospin in each channel.

The ratio in Eq.~\eqref{eq:lambda-ab} suggests how to make several isospins contribute. For $b$ of order $\sqrt a$, the probabilities for $I=a$ at $m=-1$ and $m=0$ remain comparable. More generally, as $a$ grows with $m$ fixed and $\lambda_{ab}=b(b+1)/(2a)\to\lambda$, Eq.~\eqref{eq:ladder} gives a Poisson distribution for the number of steps $k$ (Appendix~\ref{app:partner-scale}),
\begin{equation}
 p_{a+m+k}(m)\longrightarrow
 \pi_k(\lambda)=e^{-\lambda}\frac{\lambda^k}{k!},
 \qquad k\ge0 .
 \label{eq:poisson-main}
\end{equation}

We place isospin $a+r$ at site $r$ on a line. The direct and crossed pairs start at $m$ and $-m$ and take $k$ steps to the right with probability $\pi_k$. These are classical random walks with mean step count $\lambda$, which plays the role of time. The probabilities of reaching $r$ are $\pi_{r-m}$ and $\pi_{r+m}$, where $\pi_k=0$ for $k<0$.

\begin{figure}[!t]
\centering
\begin{tikzpicture}[x=1mm,y=1mm,font=\footnotesize]
  \definecolor{smallb}{RGB}{23,76,116}
  \definecolor{largeb}{RGB}{193,87,21}
  \foreach \x/\col/\bb in {10/smallb/{2.20},47/largeb/{3}}{
    \fill[\col] (\x,26) rectangle ++(2.5,2.5);
    \node[anchor=west] at (\x+3,27.25) {$b\simeq\bb\sqrt a$};
  }
  \foreach \pct in {0,10,20,30}{
    \draw[black!17,line width=.3pt] (0,{.75*\pct})--(72.6,{.75*\pct});
    \node[anchor=east,inner sep=1.2pt,font=\scriptsize]
      at (0,{.75*\pct}) {$\pct\%$};
  }
  \pgfmathsetmacro{\walktime}{4*pi/(3*sqrt(3))}
  \foreach \lam/\col/\dx in {\walktime/smallb/-1.32,4.5/largeb/1.32}{
    \foreach \r [remember=\prob as \prevprob (initially 0)] in {0,...,10}{
      \ifnum\r=0
        \pgfmathsetmacro{\prob}{exp(-\lam)}
      \else
        \pgfmathsetmacro{\prob}{\prevprob*\lam/\r}
      \fi
      \pgfmathsetmacro{\barx}{3.3+6.6*\r+\dx}
      \fill[\col] (\barx-1.16,0) rectangle (\barx+1.16,{75*\prob});
    }
  }
  \draw[black!60,line width=.4pt] (0,22.5)--(0,0)--(72.6,0);
  \foreach \r in {0,...,10}
    \node[inner sep=0pt,font=\scriptsize] at ({3.3+6.6*\r},-2.3) {$\r$};
  \node at (36.3,-6.8) {Isospin offset $r=I-a$};
  \node[rotate=90] at (-9.6,11.25) {$p_{a+r}(0)$};
\end{tikzpicture}
\caption{\textbf{Varying the isospin $b$ at fixed charge $m=0$.}
Each bar gives the probability of total isospin $a+r$ in
either channel. Increasing $b$ broadens the distribution
and shifts its peak from $a+2$ to $a+4$.}
\label{fig:probabilities}
\end{figure}
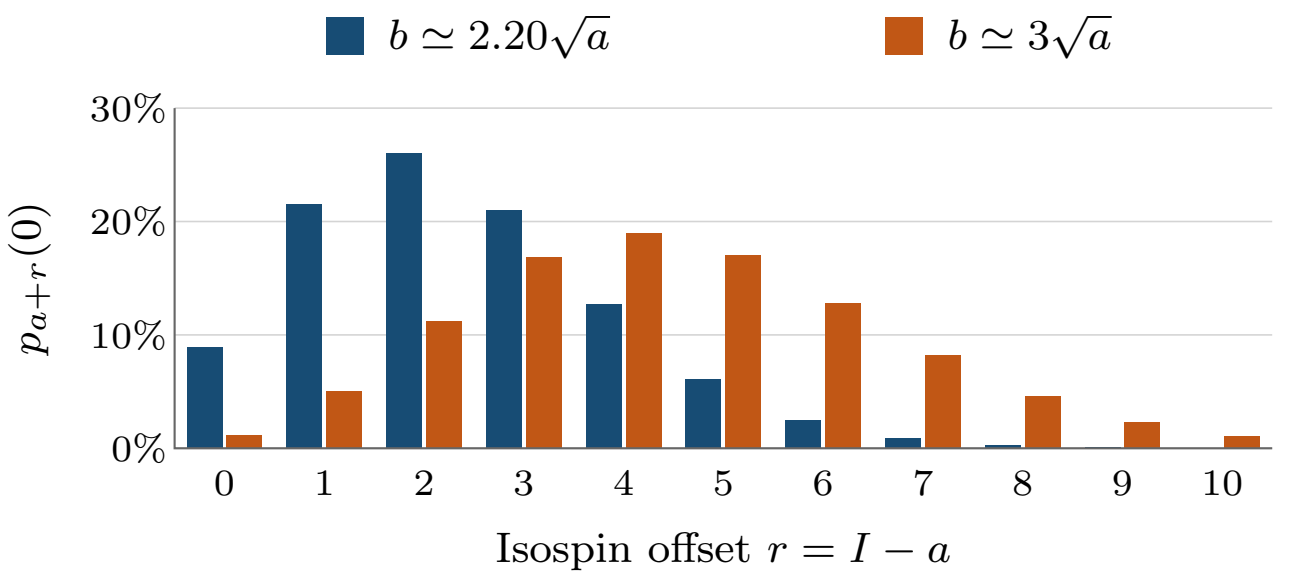

Figure~\ref{fig:probabilities} shows how $b$ changes the distribution at $m=0$. Once we fix both particles, changing $m$ shifts the distributions in opposite directions without changing $w_I$. We denote the limiting weight at a fixed offset $r$ by $u_r=\lim_{a\to\infty}w_{a+r}$, choosing a common sequence of pairs for which these limits exist. For every fixed $m$, Eq.~\eqref{eq:charge} then gives
\begin{equation}
 \sum_{k\ge0}\pi_k(\lambda)
 \big[u_{m+k}+u_{-m+k}\big]=1 .
 \label{eq:poisson-graviton}
\end{equation}

We need an \emph{occupied} partner $b$ to set the desired time. In the \hyperref[em:isospin-walk]{End Matter} we use $m=0,1$ in Eq.~\eqref{eq:poisson-graviton} to show that successive occupied isospins stay a bounded distance apart. We can therefore choose $b=\sqrt{2\lambda a}+O(1)$ for any fixed $\lambda>0$.

\begin{figure}[tb]
\centering
\begin{tikzpicture}[x=1mm,y=1mm,font=\footnotesize]
  \definecolor{directblue}{RGB}{23,76,116}
  \definecolor{crossorange}{RGB}{184,73,13}
  \definecolor{gapink}{RGB}{148,38,62}
  \definecolor{gaptint}{RGB}{251,233,236}
  \definecolor{gain}{RGB}{45,102,97}
  \draw[black,line width=.9pt] (-8,39)--(-3.4,39);
  \node[anchor=west,inner sep=0pt] at (-2,39) {Both, $m=0$};
  \fill[directblue] (17,37.85) rectangle ++(2.3,2.3);
  \node[anchor=west,inner sep=0pt] at (20.7,39) {Direct, $m=1$};
  \fill[crossorange] (45,37.85) rectangle ++(2.3,2.3);
  \node[anchor=west,inner sep=0pt] at (48.7,39) {Crossed, $m=1$};

  \fill[gaptint] (14.6,-6.5) rectangle (36.5,34.5);
  \foreach \tick/\lab in {0/0,1/0.1,2/0.2,3/0.3}{
    \draw[black!18,line width=.3pt] (0,{12+7.5*\tick})--(73,{12+7.5*\tick});
    \node[anchor=east,font=\scriptsize,inner sep=1pt]
      at (0,{12+7.5*\tick}) {$\lab$};
  }
  \foreach \tick/\lab in {1/{+0.1},0/0,-1/{-0.1}}{
    \draw[black!18,line width=.3pt] (0,{6.5*\tick})--(73,{6.5*\tick});
    \node[anchor=east,font=\scriptsize,inner sep=1pt]
      at (0,{6.5*\tick}) {$\lab$};
  }
  \node[rotate=90] at (-10.1,23.25) {Probability};
  \node[rotate=90] at (-10.1,0) {Net change};
  \pgfmathsetmacro{\walktime}{4*pi/(3*sqrt(3))}
  \foreach \r [remember=\pnow as \plast (initially 0),
               remember=\pnext as \pcurrent (initially 0)] in {-1,0,...,8}{
    \pgfmathsetmacro{\pnow}{\pcurrent}
    \ifnum\r=-1
      \pgfmathsetmacro{\pnext}{exp(-\walktime)}
    \else
      \pgfmathsetmacro{\pnext}{\pnow*\walktime/(\r+1)}
    \fi
    \pgfmathsetmacro{\xpos}{7.3*(\r+1.5)}
    \pgfmathsetmacro{\oldheight}{12+75*\pnow}
    \fill[directblue] (\xpos-2.55,12) rectangle (\xpos-.15,{12+75*\plast});
    \fill[crossorange] (\xpos+.15,12) rectangle (\xpos+2.55,{12+75*\pnext});
    \ifnum\r>-1
      \draw[white,line width=1.5pt] (\xpos-2.95,\oldheight)--(\xpos+2.95,\oldheight);
      \draw[black,line width=.82pt] (\xpos-2.95,\oldheight)--(\xpos+2.95,\oldheight);
    \fi
    \pgfmathsetmacro{\change}{\plast+\pnext-2*\pnow}
    \ifdim\change pt<0pt
      \def\barcolor{gapink}
    \else
      \def\barcolor{gain}
    \fi
    \fill[\barcolor] (\xpos-2.2,0) rectangle (\xpos+2.2,{65*\change});
    \node[font=\scriptsize,inner sep=0pt] at (\xpos,-9.1) {$\r$};
  }
  \draw[black!60,line width=.4pt] (0,34.5)--(0,12)--(73,12);
  \draw[black!60,line width=.4pt] (0,-6.5)--(0,6.5) (0,0)--(73,0);
  \node at (36.5,-13.6) {Isospin offset $r=I-a$};
\end{tikzpicture}
\caption{\textbf{Changing $m$ at fixed $b\simeq2.20\sqrt a$.}
Black marks give the probability in each channel at $m=0$.
At $m=1$ the direct distribution shifts one step right and
the crossed distribution one step left. The lower bars show
the change in their sum. Removing the three shaded isospins
would leave only increases in Eq.~\eqref{eq:poisson-graviton}.}
\label{fig:charge-split}
\end{figure}
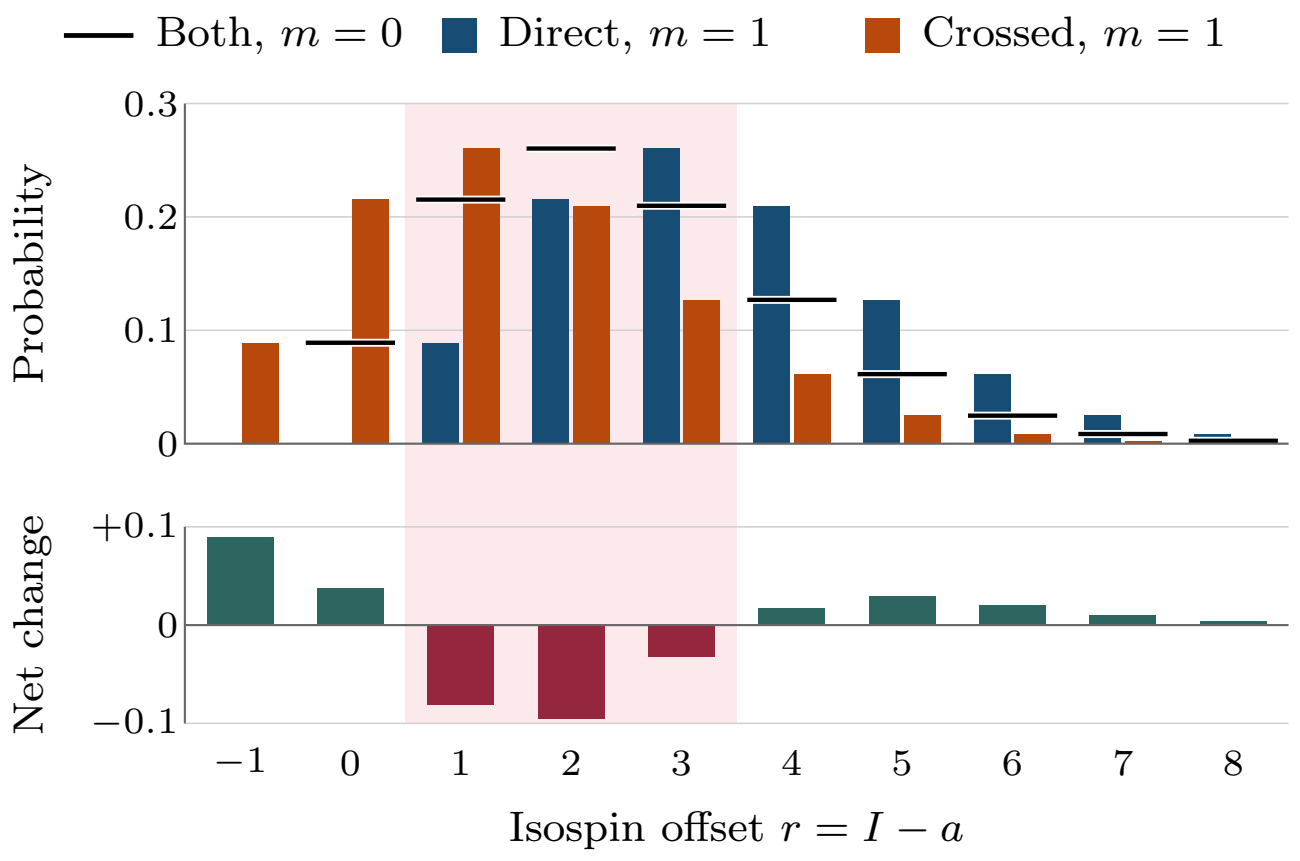

For $b\simeq2.20\sqrt a$, raising $m$ from zero to one changes the coefficient of $u_r$ from $2\pi_r$ to $\pi_{r-1}+\pi_{r+1}$. It increases for every contributing isospin except $a+1,a+2,a+3$ (Fig.~\ref{fig:charge-split} and Eq.~\eqref{eq:partner-bound}). If all three were missing, raising $m$ would increase every nonzero term in Eq.~\eqref{eq:poisson-graviton} because the weights are fixed and nonnegative, yet the graviton pole requires both sums to equal one.

Thus above every sufficiently large occupied $a$, at least one of the next three isospins occurs. This gives our first lower bound of $1/3$ on the asymptotic occupied fraction.

\subsection{How crossing gives a quantum walk}

We now want to isolate the weight of a proposed gap. For the direct channel, $u_{m+1}$ enters Eq.~\eqref{eq:poisson-graviton} with coefficient $\pi_1$ at charge $m$ and $\pi_0$ at charge $m+1$. Subtracting $\lambda$ times the second equation from the first cancels this contribution, since $\pi_1=\lambda\pi_0$. In the crossed channel the same subtraction compares two \emph{different} sites, $-m+1$ and $-m-1$.

To keep track of both channels as we cancel the other direct contributions, we write $u=(u_r)$ and reflect the list of weights, $(Ru)_m=u_{-m}$. Then
\[
 u_{-m+k}=(Ru)_{m-k}.
\]
Both walks start at $m$, with the direct walk taking $k$ steps to the right on $u$ and the crossed walk taking $k$ steps to the left on $Ru$.

With $(Su)_m=u_{m+1}$, the Poisson averages are $P_{\to}=\sum_{k\ge0}\pi_k S^k$ and $P_{\leftarrow}=\sum_{k\ge0}\pi_k S^{-k}$. Summing these series puts Eq.~\eqref{eq:poisson-graviton} in the form
\begin{equation}
 \begin{gathered}
 P_{\to}u+P_{\leftarrow}Ru=\mathbf e,\\
 P_{\to}=e^{\lambda(S-\id)},\qquad
 P_{\leftarrow}=e^{\lambda(S^{-1}-\id)},
 \end{gathered}
 \label{eq:walk-averages}
\end{equation}
where $\mathbf e$ is the list of ones required by gravity. The inverse $P_{\to}^{-1}=e^\lambda\sum_{k\ge0}(-\lambda)^kS^k/k!$ specifies which charge equations to add or subtract. At site $m$ it leaves only $u_m$ in the direct term and preserves the right-hand side since $P_{\to}^{-1}\mathbf e=\mathbf e$. We obtain
\begin{equation}
 \boxed{\begin{gathered}
 u+U_\lambda Ru=\mathbf e,\\
 U_\lambda=P_{\to}^{-1}P_{\leftarrow}
          =e^{\lambda(S^{-1}-S)} .
 \end{gathered}}
 \label{eq:walk-main}
\end{equation}

The two walks have the same spread and opposite drift. Since $S$ and $S^{-1}$ commute, their exponents subtract and the common spread cancels. The remaining generator $S^{-1}-S$ is anti-Hermitian since $S^{-1}=S^\dagger$, so $U_\lambda$ is unitary. This is a continuous-time \emph{quantum walk}~\cite{FarhiGutmann,GodsilTransfer,OrientedCycle}.

Each experiment uses probabilities, but combining the experiments gives signed amplitudes multiplying the crossed weights. Since amplitudes for paths to the same site can cancel, we tune $b$ to suppress contributions from competing sites while keeping the graviton contribution equal to one.

\subsection{The midpoint rule at zero time}

We first take $1\ll b\ll\sqrt a$, so that
$\lambda_{ab}\to0$. The walk stays at its
starting site, $U_0=\id$, and
Eq.~\eqref{eq:walk-main} gives
\begin{equation}
 u_m+u_{-m}=1 .
 \label{eq:midpoint}
\end{equation}
For fixed $m$ and sufficiently large occupied $a$, at least one of $a-m$ and $a+m$ must occur, since otherwise both terms would vanish. Equivalently, if two nearby isospins are missing, so is their midpoint whenever it is an integer (the \emph{midpoint rule}).

In any fixed-length interval sufficiently high in the spectrum, successive gaps must therefore be an odd distance apart. An even separation would give another gap between them. The outer two of three successive gaps are then an even distance apart, so their midpoint must be the middle gap. Thus nearby gaps form equally spaced \emph{runs}.

For example, in six consecutive labels there are at most two gaps. Three would have to be consecutive, which we have just excluded, or span at least six steps. This raises the asymptotic occupied fraction to at least $2/3$. The first spacing still to test is three.

\section{The fraction of occupied isospins}
\label{sec:spacing}

We show that no odd spacing below 315 can persist over arbitrarily long runs, giving an asymptotic occupied fraction of at least $314/315$. We give the main ideas here and the proofs in the End Matter and Appendix~\ref{app:line}. Table~\ref{tab:isospin-tests} lists the corresponding experiments.

\subsection{From a line to a ring}

A run of gaps with spacing $d$ lets us reduce the infinitely many weights in Eq.~\eqref{eq:poisson-graviton} to $d$ averages. For example, suppose every third isospin is missing over arbitrarily long intervals. We choose an occupied $a$ deep inside a run, one step before a gap, and group the isospins by the remainder of $I-a$ modulo three,
\[
\begin{array}{c|cccc|c}
\text{Site} & \multicolumn{4}{c|}{\text{Isospins}}
 & \text{Mean weight}\\ \hline
 0 & a & a+3 & a+6 & \cdots & v_0\\
 1 & a+1 & a+4 & a+7 & \cdots & v_1=0\\
 2 & a+2 & a+5 & a+8 & \cdots & v_2
\end{array}
\]
After three steps the walk returns to the same class, so it moves on a ring. Since we average the weights within each class, only the gaps need to repeat.

For general $d$, let $v_s$ be a limiting mean of $u_{s+nd}$ over $-K\le n\le K$ as $K$ grows, using the same sequence of $K$ for all classes. Averaging Eq.~\eqref{eq:poisson-graviton} over charges $m=r+nd$ gives
\begin{equation}
 A_r\equiv\sum_{k\ge0}\pi_k(\lambda)
 \big[v_{r+k}+v_{-r+k}\big]=1 ,
 \label{eq:class-experiments}
\end{equation}
where all site labels are understood modulo
$d$. Changing $r$ changes the starting sites
of the two walks while keeping the same
weights $v_s$. For $d=3$, crossing gives the
same equation for $m=3n+1$ and $m=3n+2$, so
we need only compare $m=3n$ and $m=3n+1$.

Repeating the argument leading to
Eq.~\eqref{eq:walk-main}, we obtain the
quantum walk on the ring,
\begin{equation}
 \boxed{v+U_\lambda Rv=\mathbf e,\qquad
 U_\lambda=e^{\lambda(S^{-1}-S)}.}
 \label{eq:ring-walk}
\end{equation}
Here $(Sv)_r=v_{r+1}$ and $(Rv)_r=v_{-r}$ with indices taken modulo $d$.

\subsection{A gap every third isospin}

At zero time the three-site equations are $2v_0=1$ and $v_1+v_2=1$. They allow $v_1=0$ because site 2 can supply the entire crossed contribution. We choose $b$ so that the crossed term at site 1 also equals $v_1$, leaving no other site to compensate for the gap.

\paragraph{Perfect state transfer.}
Reflection places $v_1$ at site 2 since $-1\equiv2$ modulo three. We therefore want the walk to return it to site 1. On three sites $U_\lambda$ fixes the mean and rotates the deviations from it by $\sqrt3\lambda$ radians. Each cyclic shift is a $120^\circ$ turn, so the two steps $2\to0\to1$ require $240^\circ$. This fixes the time and hence the isospin used in Fig.~\ref{fig:charge-split},
\begin{equation}
 \sqrt3\lambda_*=\frac{4\pi}{3},\qquad
 b\simeq\sqrt{2\lambda_*a}\simeq2.20\sqrt a .
 \label{eq:three-time}
\end{equation}

The transfer amplitude from site 2 to site 1 is then exactly one, a case of \emph{perfect state transfer}~\cite{GodsilTransfer,OrientedCycle,ComplexStateTransfer}. By unitarity all other amplitudes into site 1 must vanish, so the reflection followed by the walk gives
\[
 (v_0,v_1,v_2)\xrightarrow{R}(v_0,v_2,v_1)
 \xrightarrow{U_{\lambda_*}}(v_2,v_1,v_0).
\]
At site 1, Eq.~\eqref{eq:ring-walk} now requires $2v_1=1$, contradicting the proposed gap. The next possible spacing is five, so the occupied fraction rises to at least $4/5$.

The two experiments use the same $b$ as the test for three \emph{consecutive} gaps. To test a gap \emph{every third} isospin, we average over $m=3n$ and $m=3n+1$ instead. The first choice favors the proposed gaps and the second increases the coefficients of both remaining classes. Equation~\eqref{eq:shift-test} shows explicitly how these averages force $v_1=1/2$.

\subsection{\texorpdfstring{From three sites to $314/315$}
{From three sites to 314/315}}

\paragraph{Imperfect transfer.}
For larger spacings we need only bound the sum of the competing contributions.
To see how much suppression is needed, we
sum Eq.~\eqref{eq:class-experiments} over
all $d$ starting sites. Each channel counts
every weight once, giving
\begin{equation}
 \sum_{s=0}^{d-1}v_s=\frac d2.
\end{equation}
Since every $v_s$ is nonnegative, the remaining
sites cannot supply the required unit contribution
if their coefficients all have magnitude
below $2/d$.

For example, on five sites reflection sends
site 1 to site 4. Choosing $b\simeq3\sqrt a$
gives a transfer amplitude from site 4 to
site 1 of approximately $0.975$, while all
other amplitudes into site 1 have magnitude
below $0.16$. If $v_1=0$, the remaining
sites can therefore supply at most
\begin{equation}
 0.16\,(v_0+v_2+v_3+v_4)
 =0.16\times\frac52=0.40<1 .
 \label{eq:empty-site}
\end{equation}
This excludes a gap every fifth isospin.

For any odd prime spacing the quantum walk
can approach perfect transfer arbitrarily
closely, a property known as \emph{pretty
good state transfer}
~\cite{GodsilTransfer,OrientedCycle}.
We extend this result to odd prime powers
$d=p^\ell$ by placing the proposed gaps at
site $d/p$. Together these results exclude
every odd spacing from 3 through 13, raising
the occupied fraction to at least $14/15$,
or $93.3\%$.

\paragraph{Smaller rings.}
Since $15=3\times5$ has two distinct prime factors, the walk cannot approach a nontrivial shift of the entire ring arbitrarily closely. We choose $a$ five steps before a gap and tune the walk time so that in the limit only sites $0,5,10$ contribute at site 5. On this smaller ring we can get within $24^\circ$ of the desired rotation. If $v_5=0$, sites 0 and 10 can then supply less than $0.63$ between them.

Similar reductions, combined with positivity, exclude all remaining odd spacings below $315=3^2\cdot5\cdot7$. This is the first spacing our tests leave open.

 Thus one massive particle of integer isospin $j\ge4$ forces an asymptotic occupied fraction of integer isospins of at least
\begin{equation}
 \boxed{\frac{314}{315}\simeq99.68\%.}
\end{equation}

\section{\texorpdfstring{$\SU(3)$ and other groups}
{SU(3) and other groups}}
\label{sec:higher-rank}

We outline how the same walk gives the $314/315$ bound for any compact connected simple group, and how comparing two directions in one collision gives $100\%$ for $\SU(3)$.

\subsection{The universal bound}\label{sec:other-groups}

For $\SU(2)$ the isospins lie on a line. In higher rank a representation is a lattice point specified by several integers, its Dynkin labels. A raising operator changes a charge by a vector called a \emph{root}. Each root defines an $\SU(2)$ algebra, but several representations of the full group may contain the same isospin. We choose the collision partner so that the contribution from these other representations vanishes in the large-charge limit. This recovers our walk along the chosen root.

The midpoint rule now acts in several directions. In Appendix~\ref{app:density-lattice} we show that any local pattern of gaps occurring with positive frequency has one omission per repeating cell, meaning one missing label in each copy of a fixed lattice pattern. Along at least one root, returning to that omission takes more than one step. The walk requires at least 315 steps, so the cell contains at least 315 labels.

Root steps preserve charge under the center, the elements that commute with the whole group and act by a common phase within each multiplet. A sufficiently large center-neutral representation supplies the collision partners. It is enough that its largest isospin under the principal $\SU(2)$ subgroup be at least four. One particle in each other class of center charges, counting antiparticles, is then sufficient to cover the group. When the center is trivial, the first particle alone is enough. We give more details in Appendix~\ref{app:one-seed-positive-density}.

\subsection{\texorpdfstring{$\SU(3)$ reaches $100\%$}
{SU(3) reaches 100 percent}}

Each $\SU(3)$ representation has two labels $(p,q)$. We count points in the triangle $p+q\le H$ as $H$ grows. The charge under the center is the remainder of $p-q$ modulo three. The $\mathbf{10}=(3,0)$ in Table~\ref{tab:one-seed-density} forces unbounded growth in the class with remainder zero.

To improve on the bound from a walk in one direction, we choose the incoming colors so that a \emph{single collision} tests two proposed gaps, one in each channel. For suitable pairs the other representations contribute less than the unit weight required by gravity, as in Eq.~\eqref{em:a2-cost}. If both gaps exist, at least one of the incoming representations must itself be missing.

We first use this comparison to show that almost every representation near either axis occurs (blue regions in Fig.~\ref{fig:ranktwo}). We then test two gaps in the central band with one incoming representation near an axis. A positive fraction of gaps in the band would force a positive fraction among the \emph{other} incoming representations. We can choose successive comparisons to double the relative distance $|p-q|/\max(p,q)$ of these regions from the diagonal. This would eventually force a positive fraction of gaps in a blue region, where we have shown that the fraction tends to zero.

The $\mathbf3=(1,0)$ and its antiparticle extend the result to the two remaining classes. Thus the occupied fraction tends to $100\%$, as discussed in Appendix~\ref{app:a2-one}. In Appendices~\ref{app:type-a-reflection} and~\ref{app:remaining} we explain the stronger bounds for other groups in Table~\ref{tab:one-seed-density}.

\section{Four dimensions}\label{sec:four-d}

The graviton dispersion relation~\eqref{eq:disp}
remains valid in four dimensions. The difficulty
is to recover the nonnegative weights of
Eq.~\eqref{eq:color}, on which all our density
bounds rely. Our angular average achieves this
in $D\ge5$, but in four dimensions the graviton
pole gives a logarithmically divergent integral
$\int q\,dq/q^2$~\cite{CHMRS,HaringPole}.

We show that either of two additional assumptions
recovers the same positive sum rule. Both exploit
the fact that the forward sum of massive residues
must diverge to reproduce the graviton pole.

\paragraph{Bounding the color dependence.}
We remove the graviton pole by subtracting the
color average from the crossing-even,
spin-averaged amplitude $\mathcal A^+$,
\begin{equation}
 F=\mathcal A^+-\id\,
 \frac{\Tr_{\rm color}\mathcal A^+}{d_{AB}},
\end{equation}
where $d_{AB}$ counts the incoming color states.
We assume that $F$ admits a forward dispersion
relation with finitely many subtractions and
grows at most quadratically along a sequence
of imaginary energies, for all colors
$\alpha,\beta$,
\begin{equation}
 |F_{\alpha\beta}(iR_k,0)|\le C_{AB}R_k^2,
 \qquad R_k\to\infty .
 \label{eq:four-d-growth}
\end{equation}

Suppose no nonnegative weights reproduce the
graviton pole. If we had only two diagonal color
amplitudes to match, this would mean that every
available representation favors the same color.
Subtracting the two amplitudes would then give
residues of the same sign.

More generally, the separating hyperplane theorem
guarantees a linear combination $H$ of color
amplitudes that cancels the graviton pole while
retaining a fixed positive fraction of each
color-averaged residue. Writing $h_\nu\ge0$ for
the resulting combined residues and
$D_\nu=D_\nu(0)$, we obtain from the forward
dispersion relation
\begin{equation}
 \frac{H(iR)-H(0)}{R^2}
 =C+\sum_\nu\frac{h_\nu}{D_\nu^3}
       \frac{R^2}{D_\nu^2+R^2}.
\end{equation}
As $R$ increases, the last factor approaches
one for successively heavier particles.
The sum therefore diverges, contradicting
Eq.~\eqref{eq:four-d-growth} even along a single
sequence of energies. Hence the nonnegative
weights of Eq.~\eqref{eq:color} must exist.

\paragraph{Universality of the forward sum.}
Alternatively, we assume directly that the
leading divergence is independent of color.
Let $S_\Lambda$ be the sum of direct and crossed
forward residues up to mass $\Lambda$, weighted
by $D_\nu^{-3}$ as in Eq.~\eqref{eq:disp}.
We require
\begin{equation}
 \lim_{\Lambda\to\infty}
 \frac{S_\Lambda}{c_\Lambda}=\id,
 \qquad
 c_\Lambda=\frac{\Tr S_\Lambda}{d_{AB}}.
 \label{eq:four-d-condition}
\end{equation}
For each incoming color we divide the sum by the same
$c_\Lambda$. Equation~\eqref{eq:four-d-condition} then gives
one on the right of Eq.~\eqref{eq:charge}, while each
isospin still contributes with nonnegative weight.

We verify this condition in Appendix~\ref{app:four-d} for
massive boson pairs in a tree-level heterotic string
compactification~\cite{HeteroticTorus}.

We show in Appendix~\ref{app:four-d-growth} how to recover
the color sum rule. If each pair used in the iteration
satisfies either condition, the bounds in
Table~\ref{tab:one-seed-density} follow unchanged.
Whether ordinary twice-subtracted dispersion
relations at $t<0$ alone are sufficient remains open.

\section{Outlook}

We have shown that in five or more dimensions, and in four with an extra forward assumption, a suitable finite set of massive particles forces at least $314/315$ of the representations of any compact connected simple group to occur asymptotically. For $\SU(3)$ the fraction reaches $100\%$. 

For $\SU(2)$ our tests leave only two odd spacings open from 3 through 945, namely 315 and 945=3$\times$315. Excluding spacing 315 would therefore automatically raise the bound to $944/945$. One possibility is to test several proposed gaps simultaneously, since they must all have zero weight in the same collision. In any case, it would interesting to understand why some particular spacings are apparently much more difficult to rule out, unless they in fact correspond to a physical solution.

Even the $100\%$ asymptotic occupation we obtained for $\SU(3)$ leaves open the possibility of infinitely many isolated gaps. The higher-spin mass windows of Ref.~\cite{MassWindow} give a complementary test of individual gaps. Combining these approaches may lead to further constraints bringing us closer to a proof of completeness from basic consistency considerations.

The connection to quantum walks opens up an interesting
possibility of applying techniques from quantum information
theory to this color/gravitational bootstrap. In particular,
positivity allows even imperfect state transfer to exclude
gaps in the spectrum. A better understanding of how
efficiently quantum walks can transfer states on rings
of arbitrary size could lead to stronger density bounds.

\medskip
\noindent\emph{Acknowledgments.} LR is supported by the NSFC General Program No.~12475070 and the BJNSF International Scientist Project No.~IS24014. AI tools were used to assist with extending the argument to high gaps and several groups, manuscript editing, and figure creation.

\bibliography{references}

\clearpage
\setcounter{equation}{0}\renewcommand{\theequation}{E\arabic{equation}}\renewcommand{\theHequation}{EM.\arabic{equation}}
\setlength{\abovedisplayskip}{4.8pt plus 1pt minus 2pt}
\setlength{\belowdisplayskip}{4.8pt plus 1pt minus 2pt}
\setlength{\abovedisplayshortskip}{2pt plus 1pt}
\setlength{\belowdisplayshortskip}{3pt plus 1pt}
\section*{End Matter}
\phantomsection\label{sec:endmatter}
\subsection*{Isolating the graviton with a positive average}\label{em:sign}
We justify the sign of each term in Eq.~\eqref{eq:color} uniformly in mass and spin. We subtract the finitely many low $s$- and $u$-channel pole terms, retaining only poles a fixed distance above threshold. This leaves the graviton residue unchanged and allows expansion at $z=0$. Both $A_\nu=D_\nu(0)$ and $R_\nu=2p_\nu$, twice the center-of-mass momentum at the pole, are bounded away from zero. The scattering angle obeys $\cos\theta=1-2q^2/R_\nu^2$.

To isolate the graviton in Eq.~\eqref{eq:disp} we use
\begin{equation}
 \langle f\rangle_Q=\frac8Q\int_0^Qdq\,q^2(1-q/Q)^7 f(-q^2).
 \label{eq:packet}
\end{equation}
This gives $1/q^2$ unit weight and suppresses regular terms by $Q^2$. Since the contribution of each fixed pole vanishes as $Q\to0$, we sum over poles before taking the limit.

In $D=5$ the collision directions form a three-sphere of radius $p_\nu$, with chord distance $q$ and radial measure proportional to $q^2(1-q^2/R_\nu^2)^{1/2}dq$. To include $D_\nu^{-3}$ and cancel the square root in this measure we use the radial kernel
\begin{equation}
 f_\nu(q)=
 \frac{(1-q/Q)_+^7}
 {(1-q^2/R_\nu^2)^{1/2}(1-q^2/(2A_\nu))^3}
 \quad(0\le q\le Q),
 \label{em:radial}
\end{equation}
extended by zero beyond $Q$, where $x_+=\max(x,0)$. The averaged pole has the sign of the corresponding harmonic coefficient of $f_\nu$.

To test every harmonic at once, set $q=Qu$. The reciprocal denominator tends uniformly to one in $C^4[0,1]$ since $R_\nu,A_\nu$ stay away from zero. In the fourth derivative of $f_\nu(Qu)$ the leading term is $840(1-u)^3$ and the corrections are uniformly $O(Q^2)(1-u)^3$. Thus $f_\nu^{(4)}\ge0$ at sufficiently small $Q$, independently of $\nu$. The first four boundary terms at $Q$ vanish, so
\begin{equation}
 f_\nu(q)=\frac16\int_0^Q f_\nu^{(4)}(v)(v-q)_+^3\,dv .
 \label{em:mixture}
\end{equation}
The truncated cubic $(v-|x-y|)_+^3$ is positive definite in $\mathbb R^4$~\cite{Wendland}. Restricting it to the three-sphere gives nonnegative harmonic coefficients~\cite{Schoenberg,GegenbauerConnection}. Equation~\eqref{em:mixture} transfers this sign to every retained pole. In higher dimensions we restrict the rotational kernel to the same three-sphere, preserving positive definiteness. In Appendix~\ref{app:spin-kernel} we construct this kernel in both channels for spinning particles, taking into account the sign from fermion crossing.

Let $c_I(Q)$ be the sum of the averaged pole terms of isospin $I$ for incident isospins $a,b$. Tracing Eq.~\eqref{eq:disp} over both multiplets gives
\begin{equation}
 2\sum_I(2I+1)c_I(Q)=8\pi G_N(2a+1)(2b+1)+O(Q^2).
 \label{em:trace}
\end{equation}
The finitely many nonnegative $c_I(Q)$ are bounded, so we can choose widths tending to zero along which all converge. Dividing their limits by $8\pi G_N$ gives the weights in Eq.~\eqref{eq:color}.

For a general group the representations of $B$ and $\bar B$ can differ. The same trace bound gives positive semidefinite, group-invariant operators $W_+=W$ on $AB$ and $W_-=W^c$ on $A\bar B$. For normalized colors $\xi_A,\xi_B$ we use product states $|\xi_A,\xi_B\rangle=|\xi_A\rangle\otimes|\xi_B\rangle$ and obtain
\begin{equation}
\begin{aligned}
 1={}&\langle\xi_A,\xi_B|W|\xi_A,\xi_B\rangle\\
 &+\langle\xi_A,\bar\xi_B|W^c|\xi_A,\bar\xi_B\rangle ,
\end{aligned}
 \label{eq:operator}
\end{equation}
where $\bar\xi_B$ is the conjugate color state. If $\xi_A,\xi_B$ carry charges $x,y$ under the commuting generators, the two channels carry $x+y$ and $x-y$. At least one of these must occur, since the two contributions add to one~\cite{Calisto2025}.

\subsection*{Choosing a collision partner for each walk time}\label{em:isospin-walk}
The issue is whether a partner with the desired isospin exists before we know how dense the spectrum is. Write $E_m=\sum_I w_I p_I(m)$ for the direct contribution, so $E_m+E_{-m}=1$. For $a,b\to\infty$ with $\lambda_{ab}\to\lambda<\infty$, Appendix~\ref{app:partner-scale} gives, along a subsequence,
\begin{equation}
 E_m\longrightarrow\sum_{k\ge0}\pi_k(\lambda)u_{m+k},
 \qquad u_r=\lim w_{a+r}.
 \label{ds:poisson}
\end{equation}
Since the next isospin forced in Sec.~\ref{sec:next} is at most twice the previous one, we can choose an occupied $b$ in $[x,2x]$ for every sufficiently large $x$. Taking $x=a^{1/4}$ gives $\lambda_{ab}\to0$.

To reach every positive time we need only bound the gaps. Suppose arbitrarily long empty intervals began just above occupied $a$. Taking $x=\sqrt{6a}$ gives a subsequential limit $3\le\lambda\le12$ with $u_r=0$ for $r>0$. At $m=0$ we get $2\pi_0u_0=1$. At $m=1$ we use $\pi_1=\lambda\pi_0$ to find
\[
 1=\pi_0u_{-1}+\pi_1u_0\ge\lambda/2>1 .
\]
Thus the gaps are bounded and we can choose $b=\sqrt{2\lambda a}+O(1)$ at any fixed $\lambda>0$.

\paragraph{Excluding three consecutive gaps.}
Changing $m$ from zero to one in Eq.~\eqref{eq:poisson-graviton} replaces $2\pi_k$ by $\pi_{k-1}+\pi_{k+1}$ for $k\ge0$ and adds $\pi_0u_{-1}\ge0$. With $\pi_{-1}=0$, some $k$ with $u_k>0$ must therefore satisfy
\begin{equation}
 \pi_{k-1}+\pi_{k+1}\le2\pi_k
 \quad\Longleftrightarrow\quad
 \frac{k}{\lambda}+\frac{\lambda}{k+1}\le2 .
 \label{eq:partner-bound}
\end{equation}
We use the choice $b\simeq2.20\sqrt a$ in Fig.~\ref{fig:charge-split}, corresponding to $\lambda_*=4\pi/(3\sqrt3)$ in Eq.~\eqref{eq:three-time}. The left side exceeds two at $k=0,4$ and increases for $k\ge4$, so only $k=1,2,3$ can satisfy the inequality. Since three gaps would give $u_1=u_2=u_3=0$, for every sufficiently large occupied $a$,
\begin{equation}
 \text{at least one of }a+1,\ a+2,\ a+3\text{ occurs}.
 \label{eq:finitegap}
\end{equation}

\subsection*{The walk on a ring}\label{em:walk}
\paragraph{Averaging before comparing channels.}
In Eq.~\eqref{ds:poisson} we take $a$ deep inside a growing run of spacing $d$, always $h$ steps before a gap. Then $u_{h+nd}=0$ for every integer $n$. Along a common subsequence we form
\[
 v_r=\lim_{K\to\infty}\frac{1}{2K+1}
        \sum_{n=-K}^{K}u_{r+nd},\qquad 0\le r<d .
\]
We first take $a$ large at fixed $\lambda,m$, then average over $n$. A fixed shift alters only the end terms, so the summable Poisson tail gives Eq.~\eqref{eq:class-experiments} with $v_h=0$. Only then do we vary the walk time.

Since $P_{\leftarrow}R=RP_{\to}$, the sum of the two averages in Eq.~\eqref{eq:walk-averages} is $(\id+R)P_{\to}$. The second factor is invertible, so for odd $d$ we have $(d+1)/2$ independent equations, one for each pair of starting sites $r,-r$ and one for site zero.

\paragraph{Imperfect transfer.}
For spacing 15 the limiting rotation on sites $0,5,10$ is $216^\circ$ instead of $240^\circ$ (Appendix~\ref{app:composite-periods}). The difference of the rotations has operator norm equal to the chord $2\sin(12^\circ)$, which bounds each competing amplitude. The three weights sum to $3/2$ on this closed ring, giving at most $3\sin(12^\circ)<0.63$ if $v_5=0$.

For larger rings we use a stronger estimate. On $n$ sites write $(R_hv)_r=v_{2h-r}$ and $D=(R_h-U_\lambda R)/2$. In Appendix~\ref{app:period-certs} we prove
\begin{equation}
 \|D\|_F^2+2\|D\|_{\rm op}^2<1
 \quad\Longrightarrow\quad v_h>0 .
 \label{em:transfer}
\end{equation}
The squared norms give the sum and maximum of the squared singular values, respectively.

\paragraph{Counting gaps.}
Let $d_0$ be the smallest spacing still open to arbitrarily long runs at any stage of Table~\ref{tab:isospin-tests} after imposing the midpoint rule. Runs at smaller spacings have a common length bound $B$. The block argument of Sec.~\ref{sec:spacing} with $d_0B$ labels gives, in any interval of $L$ consecutive isospins,
\begin{equation}
 N_{\rm miss}\le L/d_0+O(1).
 \label{eq:interval-density}
\end{equation}
The constant covers low labels and the two end blocks and is independent of the interval. Thus $d_0=315$ limits the average frequency of gaps while allowing shorter runs with smaller spacings.

\subsection*{A half-integer starting isospin}
\phantomsection\label{em:half-seed}
We first obtain an integer isospin of at least four. For $a=b\ge5/2$ half-integer, suppose all outputs have $I\le a-1/2$. Then $E_{1/2}=E_{3/2}=0$ by charge conservation, so both crossed contributions equal one. Multiplying Eq.~\eqref{eq:ladder} at $m=-3/2$ by $w_I$ and summing gives
\[
 b(b+1)-3/4\le 2a-1 ,
\]
which fails for $b=a$. Hence some $I\ge a+1/2$ occurs. For $a=5/2$ this allows $I=3$. Pairing $a=3$ with $b=5/2$ would give $8\le5$ unless a half-integer isospin of at least $7/2$ occurred. Its self-collision gives the required integer isospin.

Scattering the unbounded integer isospins from the original particle then forces unbounded half-integer isospins by the triangle inequality. For half-integer $a$ and integer $b$ the offsets $I-a$ remain integral, so the arguments of Secs.~\ref{sec:walk} and~\ref{sec:spacing} apply without change.

\subsection*{\texorpdfstring{Testing two different missing outputs in $\mathrm{SU}(3)$}{Testing two different missing outputs in SU(3)}}
We illustrate the extra test available in $\SU(3)$. In units of a large scale $H$, suppose the labels $x=(A,B)$ and $y=(A,D)$ are missing, with $|B-D|<A$. The reflection $s(p,q)=(-p,p+q)$ changes the color within a multiplet. We use the half-sum $u=(x+sy)/2$ and half-difference $v=(x-sy)/2$ as incoming charges. Then $u+v=x$ and $s(u-v)=y$, so one collision tests both gaps.
If the incident multiplets occur, a larger multiplet must carry each output that contributes. Acting with a raising operator measures how far each charge lies below a highest weight. In Appendix~\ref{app:a2-one} we bound the two contributions by the resulting squared norms. In the large-$H$ limit gravity therefore requires
\begin{equation}
 1\le \frac{A+D-B}{2B}+\frac{A+B-D}{2D}.
 \label{em:a2-cost}
\end{equation}

For the pair in Fig.~\ref{fig:ranktwo}, $(A,B,D)=(2,3,2)$ gives $1/6+3/4=11/12$. Thus both gaps cannot occur when the incident multiplets are available.

\onecolumngrid\clearpage\twocolumngrid
\appendix
\linespread{1}\selectfont
\setlength{\abovedisplayskip}{4.8pt plus 1pt minus 2pt}
\setlength{\belowdisplayskip}{4.8pt plus 1pt minus 2pt}
\renewcommand{\theequation}{\thesection\arabic{equation}}\renewcommand{\theHequation}{supp.\thesection.\arabic{equation}}
\section*{Supplemental Material}
In Appendix~\ref{app:disp} we treat arbitrary spin and the two four-dimensional criteria. We derive the walk and test the allowed spacings in Appendix~\ref{app:line}, then prove the universal bound and the $\SU(3)$ result in Appendix~\ref{app:higher-rank-proofs}. We give the remaining arguments for Table~\ref{tab:one-seed-density} in Appendices~\ref{app:type-a-reflection} and~\ref{app:remaining}. We check the finite calculations in Tables~\ref{tab:one-seed-density} and~\ref{tab:isospin-tests} by running \texttt{python3 DensityChecks.py} (Python 3.9 or later).
\section{Physical polarizations and pole residues}\label{app:disp}
\subsection{Crossing and the polarization average}\label{app:spin-kernel}
To iterate the sum rule we need a polarization average that gives the physical spin trace at zero transfer, respects crossing at finite transfer and preserves positivity for every retained pole. The construction also works in $D=4$, since only the angular integral requires $D\ge5$. For spinning amplitudes see Refs.~\cite{JacobWick,SpinBootstrap,SpinSelection}.

\emph{Pairing the polarizations.} Let $v=p/M$ be the velocity of a massive particle, and let $u$ range over future unit timelike vectors with invariant measure $d\mu(u)$. With mostly-minus signature we map a vector polarization $\epsilon$ or Dirac polarization $\psi$ to the functions
\begin{equation}
 E_v\epsilon(u)=c_v\frac{\epsilon\cdot u}{(v\cdot u)^k},\qquad
 E_v\psi(u)=c_s\frac{\psi}{(v\cdot u)^k}.
 \label{app:spin-map}
\end{equation}
We pair the functions at the incoming and outgoing velocities by their inner product. For vectors this is the $L^2(d\mu)$ inner product. For spinors it is $\int d\mu(u)\,\bar\phi(u)\slashed u\psi(u)$, with $\slashed u=\gamma^\mu u_\mu$. This is positive since $\gamma^0\slashed u$ has eigenvalues $u^0\pm|\boldsymbol u|>0$. We take an integer $k$ with $2k>D$ so both integrals converge. At equal velocities rotation invariance makes each norm proportional to the physical rest-frame norm, so the constants can be chosen to make the map isometric. Tensor products, with a separate $u$ for each index, give the same construction on physical higher-spin polarizations. Any spinorial little-group representation $R$ embeds in $S\otimes(S^*\otimes R)$, where $S$ is a spinor and $S^*\otimes R$ is a tensor representation.

\emph{Crossing.} Combining the two denominators in the spinor inner product gives an integral proportional to
\[
 \int_0^1 d\alpha\,[\alpha(1-\alpha)]^{k-1}
 \frac{V^\mu}{(V^2)^{k+1/2}},\qquad V=\alpha v+(1-\alpha)v'.
\]
Since $V^2=1-\alpha(1-\alpha)t/M^2$, symmetry under $\alpha\leftrightarrow1-\alpha$ gives $(v+v')^\mu f(t)$ with $f$ analytic near zero. For $p=Mv$, $p'=Mv'$ the spin average therefore inserts
\begin{equation}
 H(v,v')=f(t)(\slashed v+\slashed v')
 \label{em:spinor-h}
\end{equation}
between the Dirac sums $S_\pm(p)=\slashed p\pm M$ for particle and antiparticle. Under $(p,p')\mapsto(-k',-k)$ the insertion changes sign and each $S_+$ becomes $-S_-$. Thus $X_\pm(p,p')=S_\pm(p)H(v,v')S_\pm(p')$ obeys
\begin{equation}
 X_+(-k',-k)=-X_-(k',k).
 \label{em:fermion-cross}
\end{equation}
Here $k,k'$ denote the crossed momenta. The endpoint order and sign agree with the crossing of a vertex $\bar u_+(p')\Gamma u_+(p)$ into $-\bar u_-(k)\Gamma u_-(k')$ for particle and antiparticle wavefunctions $u_+,u_-$~\cite{BellazziniSpin,SpinPositivity}. The crossed residue therefore retains its positive sign.

The vector integral involves only the metric and $V^\mu V^\nu$, both even under endpoint reversal. Tensor products inherit these crossing rules. In a mixed pair we can cross the boson. At fixed $t$ a common Lorentz transformation transports the two endpoints from the transfer Breit frame, so the contraction introduces no energy dependence.

\emph{Sign of each pole.} For a collision direction $n$, let $T(n)$ map the incoming polarizations to the produced particle, and let $E(n)$ be the product of the two incident isometries. In an orthonormal basis $e$ the contracted residue at directions $n,n'$ is the inner product of the two vectors
\[
 \Psi(n)=\sum_e T(n)e\otimes\overline{E(n)e}.
\]
The inner product is thus a positive definite rotationally invariant kernel in each isospin channel. A $2\pi$ rotation gives its two factors the same sign, including for a fermionic pole. The kernel has nonnegative harmonic coefficients~\cite{Schoenberg}. The average in Eq.~\eqref{em:mixture} preserves their sign in both collisions, and dividing by the number of incoming polarizations gives the normalized forward trace.

\subsection{Unbounded mass and spin at fixed representation}\label{app:spin-tower}
For a fixed particle pair in $D\ge5$ we show that positive weight requires unbounded mass and spin in that representation. In particular, choosing $a^{1/4}\le b\le2a^{1/4}$ and $m=0$ in Eq.~\eqref{eq:midpoint} gives $w_a\to1/2$. Thus the statement applies separately to every sufficiently large occupied integer isospin.

Take the trace of a nonzero representation block of $W$ or $W^c$ in Eq.~\eqref{eq:operator}. Its trace is positive, and the masses must be unbounded since every bounded mass range contributes $O(Q^2)$ to Eq.~\eqref{eq:packet}~\cite{HaringPole,Calisto2025}.

Suppose $\ell_\nu/M_\nu$ were bounded, where $\ell_\nu$ is the maximal spin projection in the scattering plane. Since $2p_\nu\sim M_\nu$, rotation by $\theta=2\arcsin(q/(2p_\nu))$ moves a unit polarization by at most $\ell_\nu|\theta|=O(q)$. In either incident rest frame the generator acquires rotation and boost coefficients $\gamma=\sqrt{1+p_\nu^2/M^2}$ and $p_\nu/M$ for mass $M$. As $\gamma|\theta|=O(q/M)$, continuity of Eq.~\eqref{app:spin-map} on the finite-dimensional rest polarizations controls both incident factors uniformly.

Thus the normalized overlap $G_\nu$ of $\Psi(n),\Psi(n')$ obeys $\operatorname{Re}G_\nu\ge1/2$ for $0\le q\le Q_0$ with a common $Q_0$. The trace bound~\eqref{em:trace} gives
\[
 Q_0^2\sum_\nu r_\nu/D_\nu(0)^3<\infty ,
\]
where $r_\nu$ is the forward residue traced over this block. At smaller widths $|G_\nu|\le1$ and $D_\nu(-q^2)\ge D_\nu(0)/2$ make the average $O(Q^2)$, contradicting the positive limiting trace. Thus $\ell_\nu/M_\nu$ is unbounded. Since only finitely many spins occur below any fixed mass, both mass and spin grow without bound along a sequence of poles in this representation.

Restricting the spectrum to the starting particles, their antiparticles and representations with such sequences preserves Eq.~\eqref{eq:operator} for every pair left in the set. The finitely many starting representations do not affect the fractions.

\subsection{Recovering the color sum rule in four dimensions}\label{app:four-d-growth}
In four dimensions the measure near zero transfer is proportional to $q\,dq$. To make the graviton integral finite, a continuous radial kernel $f$ would need $f(0)=0$. For a positive definite kernel, the two-point matrix implies $|f(q)|\le f(0)$, so requiring $f(0)=0$ would force $f$ to vanish identically.

\paragraph{Why the forward sum diverges.}
For a fixed pair $A,B$ we write the even forward pole terms as $2A_\nu T_\nu/(A_\nu^2-z^2)$, where $A_\nu=D_\nu(0)>0$ and $2T_\nu=R_\nu^s+(R_\nu^u)^{\Gamma_B}$. Here $R_\nu^s,R_\nu^u$ are the positive semidefinite forward residue matrices for $AB$ and $A\bar B$, and $\Gamma_B$ crosses the $B$ indices as in Sec.~\ref{sec:graviton}. With $\tau(T)=\Tr_{\rm color}T/d_{AB}$, the graviton pole in Eq.~\eqref{eq:disp} requires
\[
 \sum_\nu \tau(T_\nu)/A_\nu^3=\infty .
\]
Indeed, at physical angles Cauchy--Schwarz bounds the absolute traced residue by its forward trace, since it pairs production amplitudes at two rotated directions (Appendix~\ref{app:spin-kernel}). For small $|t|$, $D_\nu(t)\ge A_\nu/2$ for the retained poles. Convergence would therefore bound the color trace of the quadratic coefficient in Eq.~\eqref{eq:disp} as $t$ approaches zero, in contradiction with its graviton pole.

\paragraph{From the forward sum to the identity.}
We divide each nonzero $T_\nu$ by its color average. The coefficients below are nonnegative and sum to one,
\[
 \frac{S_\Lambda}{c_\Lambda}
 =\sum_{M_\nu\le\Lambda}
 \frac{2\tau(T_\nu)}{c_\Lambda A_\nu^3}\,
 \frac{T_\nu}{\tau(T_\nu)} .
\]
By Eq.~\eqref{eq:four-d-condition} these averages approach $\id$. The first criterion also gives averages approaching $\id$, possibly with different weights.

\paragraph{Using the bound at imaginary energy.}
Suppose no weighted averages of the normalized tensors approach $\id$, so it lies outside their closed convex hull. A separating linear functional, shifted by a multiple of $\tau$, then obeys
\[
 Y(\id)=0,\qquad Y(T_\nu)\ge\delta\,\tau(T_\nu),\qquad \delta>0.
\]
Thus $H=Y(F)$ has residues $h_\nu=2Y(T_\nu)$ of one sign, and $\sum_\nu h_\nu/A_\nu^3$ diverges.

Set $x=R^2$, $h(x)=Y(F(iR,0))$ and let the positive measure $d\mu$ place weight $2A_\nu Y(T_\nu)$ at $v=A_\nu^2$. Since the amplitude is even in $z$, its finitely subtracted forward relation takes the form
\begin{equation}
 h(x)=P_{n-1}(x)+(-x)^n
       \int\frac{d\mu(v)}{v^n(v+x)} ,
 \label{app:four-d-stieltjes}
\end{equation}
where $P_{n-1}$ is a subtraction polynomial and we may take $n\ge2$. After division by $x^{n-1}$ the integral term, up to its sign, is $\int [x/(v+x)]\,d\mu(v)/v^n$. It increases to $\int d\mu(v)/v^n$. For $n>2$, $h(x)/x^{n-1}$ tends to zero along the sequence in Eq.~\eqref{eq:four-d-growth}. The moment must therefore be finite and cancel the coefficient of $x^{n-1}$ in the polynomial. Substituting $x/(v+x)=1-v/(v+x)$ then reduces Eq.~\eqref{app:four-d-stieltjes} by one subtraction. At $n=2$ boundedness of $h(x)/x$ along the same sequence gives
\[
 \int\frac{d\mu(v)}{v^2}
 =2\sum_\nu\frac{Y(T_\nu)}{A_\nu^3}<\infty .
\]
This contradicts the divergence just proved, so $\id$ belongs to the closed convex hull.

\paragraph{Repeating the collision.}
For either criterion we apply the weights that give $\id$ in the limit to the pairs $(R_\nu^s,R_\nu^u)/(2\tau(T_\nu))$. Both matrices are positive semidefinite and their traces add to $d_{AB}$. Their averages therefore converge along a subsequence to $W,W^c$ in Eq.~\eqref{eq:operator}. Any absent representation still has zero weight.

For $\SU(2)$ we identify the two color spaces and average the two reactions. The weight of isospin $I$ is
\[
 w_I=\frac{\Tr[P_I^s(W+W^c)]}{2(2I+1)}\ge0 .
\]
This gives the second line of Eq.~\eqref{eq:color} without a transfer average. If $a=b=4$ and no higher isospin occurs, Eqs.~\eqref{eq:two-colors} and~\eqref{eq:lambda-ab} again give $w_3p_3(-1)=-1/4$. Positivity forces a larger isospin, which we can use in the next collision. The spacing tests use only Eq.~\eqref{eq:charge} with the same weights for all incoming colors of each pair. For other groups we use Eq.~\eqref{eq:operator} directly.

\subsection{A four-dimensional string check}\label{app:four-d}
We verify Eq.~\eqref{eq:four-d-condition} for any fixed massive boson pair in the tree-level $E_8\times E_8$ heterotic compactification on a six-torus with a self-dual circle and unbroken $\SU(2)$~\cite{HeteroticTorus}. The sphere amplitude is a rational matrix $R(x,y)$ times~\cite{SphereFourPoint}
\[
 V(x,y)=\frac{\Gamma(1-x)\Gamma(1-y)\Gamma(1+x+y)}
 {\Gamma(1+x)\Gamma(1+y)\Gamma(1-x-y)} .
\]
Here $y=t/\Delta$, $x=(s-M_A^2-M_B^2-2P_A\cdot P_B)/\Delta$, $P_A,P_B$ are compact right-moving momenta and $\Delta=4/\alpha'$ is the level spacing in mass squared, with $\alpha'$ the inverse string tension in the convention $T_{\rm string}=1/(2\pi\alpha')$. Since $V(x,0)=1$ and $\operatorname{Res}_{x=n}V=y+O_n(y^2)$, the forward residue at level $n$, in the convention $1/(M_n^2-s)$, is $-\lim_{t\to0}tR(n,t/\Delta)$ once $n$ exceeds the finitely many collision poles of $R$. The forward graviton pole fixes its leading term to $8\pi G_N D_n(0)^2\id$ with error $O_{AB}(D_n(0))$. With the weights $D_n(0)^{-3}$ each channel contributes $8\pi G_N\id/D_n(0)$ up to a summable error of order $D_n(0)^{-2}$. Since the spacing in mass squared is $\Delta$, summing both harmonic series gives
\begin{equation}
 S_\Lambda=\frac{16\pi G_N}{\Delta}
 \log\frac{\Lambda^2}{\Delta}\,\id+\mathcal O_{AB}(1).
 \label{eq:four-d-example}
\end{equation}

For an explicit level check, we pair a maximal-charge isospin-four scalar of mass squared $15\Delta$ with an isospin-one scalar of mass squared $\Delta/100$ carrying spectator-circle momentum. With orthogonal internal polarizations the direct residues for the second charge $m=+1,0,-1$ are $Cn\big((n-8)_+,n,n+8\big)$ in that order, with common normalization $C>0$. They follow by extracting equal left and right powers $n-1$ in the sphere correlator, as in the ancillary code. Crossing reverses $m$, so the two residues sum to $2Cn^2$ for all three preparations at every $n\ge8$. Dividing by $(n\Delta)^3$ gives the same $2C/(\Delta^3 n)$ for each charge. Only the first seven levels distinguish the charges, so the normalized sums agree up to $O(1/\log N)$ at level cutoff $N$. We check the first 128 levels with \texttt{python3 DensityChecks.py -{}-only 4d}.

\section{From the graviton sum rule to an isospin density}\label{app:line}

\begin{table*}[t]
\caption{\textbf{Scattering experiments for the isospin bound.}
We keep the first particle in $|a,a\rangle$ and vary the charge $m$ of the second at fixed isospin $b$ within each row.
Above the dividing line we use individual charges. Below it we test arbitrarily long runs of gaps at spacing $d$.
Each $dn+r$ denotes a separate average over integers $n$ at fixed $r$. Crossing gives the same equation for $r$ and $-r$.
The last two columns give cumulative upper and lower bounds on the missing and occupied fractions, respectively, over long intervals.}
\label{tab:isospin-tests}
\centering
\footnotesize
\setlength{\tabcolsep}{3pt}
\renewcommand{\arraystretch}{1.15}
\begin{tabular*}{\textwidth}{@{\extracolsep{\fill}}lcllccc@{}}
\hline\hline
Probe $b$ & Time $\lambda$ & Charges $m$ & Pattern excluded & Spacing $d$ & Missing & Occupied\\ \hline
$a$ & --- & $0,1$ & Largest integer isospin $a\ge4$ & --- & --- & ---\\
$2.20\sqrt a$ & $\lambda_*$ & $0,1$ & Three consecutive gaps & $1$ & $2/3$ & $1/3$\\
$|m|\le b\ll\sqrt a$ & $0$ & Each fixed $m$ & Unequal or even spacings nearby & --- & $1/3$ & $2/3$\\ \hline
$2.20\sqrt a$ & $\lambda_*$ & $3n,\ 3n+1$ & Gaps at $a+1,a+4,a+7,\ldots$ & $3$ & $1/5$ & $4/5$\\
$3\sqrt a$ & $9/2$ & $5n,\ 5n+1,\ 5n+2$ & Gaps at $a+1,a+6,a+11,\ldots$ & $5$ & $1/7$ & $6/7$\\
$\sqrt{42a}$ & $21$ & $7n+r,\quad r=0,\ldots,3$ & Gaps at $a+1,a+8,a+15,\ldots$ & $7$ & $1/9$ & $8/9$\\
$\sqrt{66a}$ & $33$ & $9n+r,\quad r=0,\ldots,4$ & Gaps at $a+3,a+12,a+21,\ldots$ & $9$ & $1/11$ & $10/11$\\
$\sqrt{284a}$ & $142$ & $11n+r,\quad r=0,\ldots,5$ & Gaps at $a+3,a+14,a+25,\ldots$ & $11$ & $1/13$ & $12/13$\\
$\sqrt{360a}$ & $180$ & $13n+r,\quad r=0,\ldots,6$ & Gaps at $a+4,a+17,a+30,\ldots$ & $13$ & $1/15$ & $14/15$\\
$\sqrt{11502a}$ & $5751$ & $15n+r,\quad r=0,\ldots,7$ & Gaps at $a+5,a+20,a+35,\ldots$ & $15$ & $1/17$ & $16/17$\\
$\sqrt{2\lambda_d a}$ & $\lambda_d$ & $dn+r,\quad 0\le r\le(d-1)/2$ & Remaining odd spacings below 315 & $17$--$313$ & $1/315$ & $314/315$\\
\hline\hline
\end{tabular*}
\par\smallskip
\parbox{\textwidth}{\raggedright
For positive walk times we choose an occupied $b$ within $O(1)$ of $\sqrt{2\lambda a}$, with $\lambda_*=4\pi/(3\sqrt3)$ and $\sqrt{2\lambda_*}\simeq2.20$.
For example, at $d=9$ we choose $a$ three steps before a gap and $b\simeq\sqrt{66a}$. The five charge averages force $v_3>0$, contradicting the proposed gaps. For $d\ge17$ the walk time depends on the spacing (Appendices~\ref{app:period-certs} and~\ref{app:composite-periods}).}
\end{table*}

\subsection{From the raising operator to the Poisson law}\label{app:partner-scale}

Pointwise convergence of the probabilities would leave open whether large offsets $k$ could contribute after multiplication by $w_I$. We bound both tails at once. For $a,b\to\infty$ with $\lambda_{ab}\to\lambda<\infty$, put $I=a+m+k$ and
\[
 p_{m,k}=p_I(m),\qquad c_{m,k}=w_I p_{m,k}.
\]
The Clebsch--Gordan recurrence~\eqref{eq:ladder} at fixed $I$ raises $m$ by one and reduces $k$ by one~\cite{Varshalovich}. Thus for $1\le k\le b-m$,
\begin{equation}
 c_{m,k}=\frac{b(b+1)-m(m+1)}
 {k(2a+2m+k+1)}\,c_{m+1,k-1}.
 \label{ds:ratio}
\end{equation}
The same identity holds for $p_{m,k}$. The factor is bounded by $C/k$ uniformly in $m,k$, since $b=O(\sqrt a)$ and $|m|\le b$. Since $E_m=\sum_k c_{m,k}\le1$, positivity gives $c_{m,0}\le1$, and normalization gives $p_{m,0}\le1$. Both sequences are therefore bounded by $C^k/k!$, with zeros outside the allowed range.

Take a common subsequence along which $p_{r,0}\to t_r$ and $c_{r,0}\to z_r$ for every fixed integer $r$. Iterating Eq.~\eqref{ds:ratio} gives $p_{m,k}\to\lambda^k t_{m+k}/k!$ and the same limit with $z$ for $c$. Summing the first limit gives $e^{\lambda S}t=\mathbf{e}$, where $\mathbf{e}$ is the constant sequence of ones. Indeed, the $m$th component on the left is $\sum_{k\ge0}\lambda^k t_{m+k}/k!$, the limit of $\sum_k p_{m,k}=1$. Since $S$ is bounded on bounded sequences and $S\mathbf{e}=\mathbf{e}$, inversion gives $t_r=e^{-\lambda}$. Thus $w_{a+r}\to u_r=e^\lambda z_r$ and $0\le u_r\le e^\lambda$. The factorial bound permits summation of both limits, proving Eqs.~\eqref{eq:poisson-main} and~\eqref{ds:poisson}.

\paragraph{Combining the charge averages.}
The cancellation illustrated in Sec.~\ref{sec:walk} can be carried out to all orders. Writing $A_r$ for the charge average in Eq.~\eqref{eq:class-experiments}, the inverse $P_{\to}^{-1}=e^{\lambda(\id-S)}$ gives
\[
 e^\lambda\sum_{n\ge0}\frac{(-\lambda)^n}{n!}A_{r+n}=1 .
\]
Indeed, the coefficient of $v_{r+j}$ from $j$ total steps in the direct channel is $\lambda^j\sum_{n=0}^j(-1)^n\binom jn/j!$, equal to zero for $j>0$ and one for $j=0$. The series converges even on bounded sequences on the full line.

To see the effect on the crossed channel, we follow a wave $f_r=e^{ir\theta}$ around the ring, with $\theta=2\pi j/d$ for integer $j$. Since $Sf=e^{i\theta}f$, the two averages damp it equally and rotate its phase in opposite directions,
\[
 P_{\to,\leftarrow}f=e^{-\lambda(1-\cos\theta)}
 e^{\pm i\lambda\sin\theta}f .
\]
Their common damping cancels in the ratio,
\begin{equation}
 U_\lambda f=P_{\to}^{-1}P_{\leftarrow}f
 =e^{-2i\lambda\sin\theta}f .
 \label{eq:walk-phase}
\end{equation}
The relation between the antisymmetric part of a classical generator and Schr\"odinger evolution was studied in Ref.~\cite{Qian2012}. Here crossing supplies the reversed walk. On the full line $U_\lambda$ is unitary on square-summable sequences, while its series acts also on the bounded weights $u_r$.

\paragraph{Relation to the dynamical $r$-matrix.}
For $\SU(2)$ identify a list $x_m$ with the diagonal operator $X$ on the isospin-$b$ multiplet $V_b$. This is the zero-charge subspace of $V_b\otimes V_b^*$. In the normalization of Eq.~\eqref{eq:ladder}, the basic rational dynamical $r$-matrix~\cite[Eq.~(3.3)]{EtingofSchiffmann} at isospin $a$ is $(J_+\otimes J_- - J_-\otimes J_+)/(2a)$, with $J_-=J_+^\dagger$. The dual generator acts by minus right multiplication, so
\[
 -r(a)X=\frac{J_+XJ_- - J_-XJ_+}{2a}.
\]
At fixed $m$ the two ladder factors divided by $2a$ are $[b(b+1)-m(m\mp1)]/(2a)\to\lambda$. The $m$th diagonal entry therefore tends to $\lambda(x_{m-1}-x_{m+1})$, precisely the exponent in Eq.~\eqref{eq:walk-main}. This identifies the color operator without assuming integrability of the scattering amplitudes.

\paragraph{The rotation and the two experiments on three sites.}
The constant mode is fixed, and the other two modes are conjugates. At $\theta=2\pi/3$, Eq.~\eqref{eq:walk-phase} gives $e^{-i\sqrt3\lambda}$. Equating this to the phase $e^{-4\pi i/3}$ of $S^{-2}$ gives Eq.~\eqref{eq:three-time}.

To evaluate Eq.~\eqref{eq:class-experiments} on three sites, let $K$ be the Poisson step count at $\lambda_*=4\pi/(3\sqrt3)$ and put $\omega=e^{2\pi i/3}$. Summing the probabilities in Eq.~\eqref{eq:poisson-main} gives
\[
 \Pr(K\equiv r\bmod 3)
 =\frac13\sum_{j=0}^2\omega^{-jr}e^{\lambda_*(\omega^j-1)} .
\]
The probabilities at sites $0,1,2$ are $(P,P+\epsilon,P)$ with $\epsilon=e^{-2\pi/\sqrt3}$ and $P=(1-\epsilon)/3$. For $m=3n$ both channels favor site 1. For $m=3n\pm1$ they favor sites 0 and 2.

Writing $C=2P(v_0+v_1+v_2)$, the two averages in Eq.~\eqref{eq:class-experiments} are
\begin{equation}
 \begin{aligned}
 m=3n:\quad &A_0=C+2\epsilon v_1=1,\\
 m=3n\pm1:\quad &A_1=C+\epsilon(v_0+v_2)=1.
 \end{aligned}
 \label{eq:shift-test}
\end{equation}
Subtracting the two equations gives $2v_1=v_0+v_2$, and either equation then gives $v_1=1/2$. Equivalently, with $\bar A=(A_0+2A_1)/3$, the inverse average at site 1 is $\bar A+(A_0-\bar A)/\epsilon=2v_1$. This exhibits the signed combination of physical charge averages that implements perfect transfer.

\subsection{Transfer and positivity}\label{app:period-certs}

Since the walk commutes with translations and fixes constants, unit transfer from $-h$ to $h$ shifts every site by $2h$. On $n$ sites write $T=U_\lambda R$, allowing limits on closed subrings. If $v_h=0$, positivity and $\sum v_s=n/2$ give
\[
 1=\sum_{s\ne h}T_{hs}v_s\le\frac n2\max_{s\ne h}|T_{hs}| .
\]
For $n=5$ the two independent modes must rotate by $144^\circ,288^\circ$ modulo whole turns. Allowing an extra turn of the first gives arrival times $4.62,4.28$ by Eq.~\eqref{eq:walk-phase}. At $\lambda=9/2$, with $\theta_k=2\pi k/5$, we get
\[
 T_{1r}=\frac15+\frac25\sum_{k=1}^2
 \cos\big[(1+r)\theta_k-9\sin\theta_k\big].
\]
At $r=0,2,3,4$ this gives $0.036,-0.020,-0.150,0.159$ to three decimals, proving Eq.~\eqref{eq:empty-site}.

\paragraph{The general bound.}
The desired shift gives $S^{-2h}R=R_h$, reflection about $h$. For $g=v-\mathbf{e}/2$ we have $Tg=-g$. Hence the error $D=(R_h-T)/2$ satisfies
\[
 Dg=(g+R_hg)/2,\qquad (Dg)_h=g_h .
\]
All rows of $D$ have equal Euclidean norm since $DR$ is a difference of functions of $S$. If $v_h=0$, Cauchy--Schwarz at $h$ gives
\[
 \frac14=|(Dg)_h|^2\le\frac{\|D\|_F^2}{n}\,\|g\|^2 .
\]
The overlap of the nonnegative weights with their reflection gives a second bound,
\begin{align*}
 0\le v^tR_hv
 &=n/4+2\|Dg\|^2-\|g\|^2\\
 &\le n/4-(1-2\|D\|_{\rm op}^2)\|g\|^2 .
\end{align*}
Adding the two inequalities after multiplying the first by $n$ gives $\|D\|_F^2+2\|D\|_{\rm op}^2\ge1$, proving Eq.~\eqref{em:transfer}.

\paragraph{Choosing a finite probe.}
To test a gap at $a+h$ we choose a time approximating the shift by $2h$. At angle $\theta_k=2\pi k/d$ half the mismatch between the walk and the desired shift is
\[
 e_k=\min_{j\in\mathbb Z}|\lambda\sin\theta_k-h\theta_k-j\pi|.
\]
The singular values of $D$ are $|\sin e_k|\le e_k$. Pairing opposite modes in Eq.~\eqref{em:transfer}, we need only find any $\lambda$ with
\begin{equation}
 2\Big(\sum_k e_k^2+\max_k e_k^2\Big)<1,\qquad
 1\le k\le(d-1)/2 .
 \label{eq:probe-time-test}
\end{equation}
For $d=5,7,9,11,13,15$ the times and offsets $h$ in Table~\ref{tab:isospin-tests} make the left side of Eq.~\eqref{eq:probe-time-test} smaller than $0.8$. We round $(\lambda\sin\theta_k-h\theta_k)/\pi$ to the nearest integer and bound the sine by its degree-23 Taylor polynomial with error at most $\pi^{25}/25!$, using $0<\pi-3.141592653589793<10^{-15}$. For example, $d=15$, $h=5$, $\lambda=5751$ gives less than $0.705$. For each spacing we need only one time at which the inequality holds. The large-$a$ limit is taken first at fixed $\lambda$, and the inverse average amplifies mode $\theta$ by $e^{\lambda(1-\cos\theta)}$. The test gives no finite onset scale for $a$.

\paragraph{When a shift is possible.}
On a ring of $d$ sites the allowed angles in Eq.~\eqref{eq:walk-phase} are $\theta_k=2\pi k/d$. To return the amplitude from $-h$ to $h$, we seek one sequence of times such that
\[
 e^{-2i\lambda\sin\theta_k}\longrightarrow e^{-2ih\theta_k}
 \quad\text{for every } k .
\]
Kronecker's approximation theorem~\cite{Kronecker} allows prescribed limiting phases exactly when they respect every integer relation among the frequencies. Recurrence on the torus permits positive times.

The prime case was established in Ref.~\cite{OrientedCycle}. For an odd prime power $d=p^\ell$ take $h=d/p$. Given a relation $\sum_k c_k\sin\theta_k=0$ over the positive frequencies, the polynomial
\[
 F(X)=\sum_{k=1}^{(d-1)/2}c_k(X^k-X^{d-k})
\]
vanishes at 1 and at a primitive $d$th root. It is divisible by $(X-1)\Phi_d(X)$, where $\Phi_d$ is the cyclotomic polynomial. Since $\Phi_d(1)=p$, we have $p\mid F'(1)$ and hence $p\mid\sum k c_k$. The desired angles $-2h\theta_k$ thus obey the relation modulo $2\pi$, giving $U_\lambda\to S^{-2h}$.

Conversely, for each prime $p\mid d$ the sines at $k=1+jd/p$, $0\le j<p$, sum to zero. A limiting shift $S^s$ must obey the same relation in its angles, so $sp/d+s(p-1)/2$ is integral. For odd $d$ this forces $d\mid sp$. Two distinct prime divisors therefore require $d\mid s$, leaving only the identity.

\subsection{Excluding the remaining spacings}\label{app:composite-periods}

A walk on $d=nq^\ell$ sites, with $q$ an odd prime coprime to $n$, can approach a motion on a smaller ring. We choose integers $B_0,\ldots,B_{n-1}$ modulo $q$ so that the limiting Fourier multipliers repeat every $n$ modes,
\begin{equation}
 \exp(-2\pi i B_{k\bmod n}/q),\qquad
 B_{-k}=-B_k\pmod q .
 \label{ds:blocks}
\end{equation}
The inverse Fourier sum then vanishes at displacements not divisible by $q^\ell$. The sites $0,q^\ell,\ldots,(n-1)q^\ell$ form a closed ring preserved by reflection. A proposed gap at $hq^\ell$ becomes site $h$ on this ring. The argument applies at limiting phases because $v\ge0$ and $\sum v_r=d/2$ allow a convergent subsequence retaining the zero at the gap.

\paragraph{Attainable phases.}
Write $\Phi_n(X)=\sum_j f_jX^j$. We need only check
\begin{equation}
 \sum_j f_j B_{i+j}=0\bmod q,\qquad
 0\le i<n-\deg\Phi_n .
 \label{ds:modular}
\end{equation}
Indeed, the polynomial $F$ of any sine relation is divisible by $\Phi_d$. Modulo $q$,
$\Phi_d(X)=\Phi_n(X)^{q^{\ell-1}(q-1)}$, by the cyclotomic quotient formula. Reducing $F$ modulo $X^n-1$ thus leaves a multiple of $\Phi_n$ over the field modulo $q$. Pairing its coefficients with $B$ gives $2\sum_k c_k B_{k\bmod n}=0\bmod q$ by Eq.~\eqref{ds:modular}, which proves compatibility.

\paragraph{Accuracy of transfer.}
On the smaller ring let $\delta_k$ be the distance of $B_k/q-2hk/n$ to the nearest integer. Since $DR=(S^{-2h}-U)/2$, where $U$ is the limiting walk restricted to this ring, the singular values of $D$ are $|\sin(\pi\delta_k)|$. Equation~\eqref{em:transfer} therefore excludes the gap whenever
\begin{equation}
 \pi^2 Q<1,\qquad
 Q=\sum_{k=0}^{n-1}\delta_k^2+2\max_k\delta_k^2 .
 \label{ds:quadratic}
\end{equation}

For $d=15$ we want the two-step shift on $0,5,10$. This requires a turn of $2/3$ on the reduced ring. The nearest fifth is $3/5$, or $216^\circ$, so we take $n=3$, $q=5$, $h=1$ and $B=(0,3,2)$. The entries sum to zero modulo five as required by $\Phi_3=1+X+X^2$. The difference from the desired turn is $2\pi/15$ radians, giving
\begin{equation}
 \|D\|_F^2+2\|D\|_{\rm op}^2
 =4\sin^2(\pi/15)<1 ,
 \label{ds:fifteen}
\end{equation}
forcing $v_5>0$ in the original ring.

\paragraph{The 75 spacings with two prime divisors.}
For $d=pq^\ell$ take $n=p$, $h=1$, and round $2qk/p$ to the nearest integer $B_k$. Antisymmetry is sufficient in Eq.~\eqref{ds:modular} because $\Phi_p$ has all coefficients one. For $1\le k\le(p-1)/2$, the distances $\delta_k$ are a permutation of $k/(pq)$, giving
\[
 Q=\frac{p(p^2-1)+6(p-1)^2}{12p^2 q^2}.
\]
This accounts for 64 periods below 315. In four cases, $45$, $135$, $175$ and $275$, we take $p>q$.

For the other eleven take $n=3^s$, $s\ge2$, and $h=n/3$. Now $\Phi_n=1+X^h+X^{2h}$, so the three entries at $i,i+h,i+2h$ must sum to zero modulo $q$. Their common target is $2qi/3$ modulo $q$. For $3\mid i$ take zeros. Otherwise round two entries to the nearest integer and adjust the third by one unit to satisfy the sum, reflecting the choices at negative indices. The three errors are $1,1,2$ in units of $1/(3q)$, giving
\[
 Q=\frac{4(n+6)}{27q^2}.
\]

\paragraph{The seven spacings with three prime divisors.}
All are squarefree, since the first repeated factor would give at least $3^2\cdot5\cdot7=315$. In each row $d=nq$, $h=n/3$ and $B_{-k}=-B_k$ modulo $q$.
\[
\begin{array}{r@{\quad}rr@{\quad}l@{\quad}r}
d&n&q&B_1,\ldots,B_{(n-1)/2}&Q\\ \hline
105&15&7 &4,3,0,4,2,0,4&2/21\\
165&15&11&7,5,0,7,4,0,6&34/363\\
195&15&13&7,5,0,8,5,1,8&50/507\\
231&21&11&8,3,0,8,3,0,7,3,0,8&58/1089\\
255&15&17&10,7,0,10,6,0,10&18/289\\
273&21&13&10,4,0,9,4,0,9,3,0,9&106/1521\\
285&15&19&11,7,0,11,8,0,12&24/361
\end{array}
\]
For example, the first row tests a gap at $5\cdot7=35$ on the original ring. The positive-frequency errors in units of $1/21$ are $2,2,0,2,1,0,2$, giving $\pi^2 Q=2\pi^2/21<1$. Together with the 74 odd prime powers, these constructions cover all 156 odd periods from 3 through 313. The ancillary code checks the congruences, counts and bounds with rational numbers. The largest $Q$ is $44/441$ at $d=189$, for which even $(22/7)^2Q<1$.

\paragraph{Additional periods for higher rank.}
For the stronger bounds in Appendices~\ref{app:type-a-reflection} and~\ref{app:remaining} we also use linear combinations of the same equations. On the reduced ring, the multiplier $e^{-2i\phi_k}$ in Eq.~\eqref{ds:blocks} has $\phi_k=\pi B_k/q$. With $\theta_k=2\pi k/n$, taking the Fourier transform of Eq.~\eqref{eq:ring-walk} and multiplying by $e^{i\phi_k}$ gives
\begin{equation}
 \sum_{r=0}^{n-1}v_r\cos(r\theta_k-\phi_k)=0,
 \qquad 1\le k\le(n-1)/2 .
 \label{ds:phase}
\end{equation}
Here $v_r$ refers to the $n$ retained sites. We use the integers $B_k$ to check that
\[
 y_0+\sum_{k=1}^{(n-1)/2}y_k\cos(r\theta_k-\phi_k)
 \le {\bf1}_{r=h},\qquad y_0>0 .
\]
Summing with weights $v_r$ gives $v_h\ge ny_0/2$. For phase compatibility we check that the $B_k$ sum to zero modulo $q$ on every regular polygon of frequencies with a prime number of vertices. Such polygons generate the integer relations among roots of unity~\cite[Thm.~2.2]{LamLeung}. We include the integer coefficients for these tests above 315 in \texttt{DensityChecks.py}. In particular, among the 314 odd spacings from 317 to 943, 101 are prime powers and the other 213 are excluded by positive lower bounds on the weight of a proposed gap. This leaves 945 as the next open spacing for $\SU(2)$. Appendix~\ref{app:joint-index} lists those left open below 1925.

\subsection{Sharp starting isospins}\label{app:sharp}
To show that the starting thresholds cannot be lowered using the color equation alone, we exhibit finite sets closed under all the pair tests. As an example, two isospin-one particles have $I=0,1,2$. In a real basis $(P_0^s)_{ij,kl}=\delta_{ij}\delta_{kl}/3$, where $i,j$ and $k,l$ are the incoming and outgoing colors. The projectors $P_1^s,P_2^s$ select the antisymmetric and symmetric traceless parts. Exchanging $j$ and $l$ gives the crossed projectors. Matching the three products of Kronecker deltas in Eq.~\eqref{eq:color} gives
\begin{equation}
 w_1+w_2=1,\qquad w_0=\tfrac32-2w_2 .
 \label{eq:one-example}
\end{equation}
Thus $w_2=0$ is allowed with $w_0=3/2$ and $w_1=1$.

We verify Eq.~\eqref{eq:color} for each pair $a\ge b$ in $\{0,1,2,3\}$ or $\{0,\tfrac12,1,\tfrac32,2\}$. Let $L$ be the largest label of the chosen set. If $a+b\le L$, taking $w_I=1/2$ in every allowed channel is sufficient.

For $L<a+b\le L+1$ only $I=a+b$ is missing. Crossing reverses $\mathbf J_B$, so the direct operator $(\id-\mathbf J_A\cdot\mathbf J_B/(ab))/2$ and its crossed partner sum to $\id$. Its eigenvalues
\[
 w_I=\frac{(a+b)(a+b+1)-I(I+1)}{4ab}
\]
are nonnegative and vanish at $I=a+b$. For the four remaining pairs the following weights solve Eq.~\eqref{eq:color} by substitution, with unlisted weights zero.
\[
\begin{array}{ccl}
 L&(a,b)&\text{Nonzero weights}\\ \hline
 3&(3,2)&w_1=7/10,\ w_2=7/5,\ w_3=6/5\\
 3&(3,3)&w_0=7/2,\ w_3=3\\
 2&(2,3/2)&w_{3/2}=5/2\\
 2&(2,2)&w_1=5/4,\ w_2=7/4
\end{array}
\]
The ancillary code checks every matrix element for both sets. Their realization in a full gravitational theory remains open.

\section{Counting representations at higher rank}\label{app:higher-rank-proofs}
For a compact connected simple group of rank $r$, let $N(H)$ count the allowed highest weights whose Dynkin labels sum to at most $H$, and $N_{\rm occ}(H)$ those carried by massive particles. The labels are lattice points in an $r$-dimensional simplex, so $N(H)$ grows as $H^r$. The fraction bounded in Table~\ref{tab:one-seed-density} is
\begin{equation}
 \underline\rho=\liminf_{H\to\infty}N_{\rm occ}(H)/N(H).
 \label{eq:single-seed-positive-density}
\end{equation}

A weight gives the charges under $r$ independent commuting generators. We choose simple roots $\alpha_i$ so that each positive root in the set $\Phi^+$ is a nonnegative integer combination of them. Their integer span $Q=\sum_i\mathbb Z\alpha_i$ is the root lattice. Two allowed highest weights differ by an element of $Q$ precisely when their center charges agree~\cite{FultonHarris}. The Dynkin labels of a weight $\lambda$ are $\langle\lambda,\alpha_i^\vee\rangle$, where the coroot is $\alpha^\vee=2\alpha/(\alpha,\alpha)$. Reflections perpendicular to roots generate the Weyl group. We write $x^+$ for the unique representative of its orbit with nonnegative Dynkin labels.

\subsection{Why an unbounded spectrum occupies a positive fraction}
\label{app:one-seed-positive-density}
We show that collisions force at least a constant times $H^r$ distinct representations below height $H$. First we vary the incident charge directions to locate occupied neighborhoods, then resolve individual labels inside each one. The dominant chamber is the region of nonnegative Dynkin labels. Its walls are the faces where a label vanishes.

\paragraph{Unbounded growth from one particle.} Outside the types of $\SU(2)$, $\SU(3)$ and $G_2$, each algebra contains an $\mathfrak{so}(5)$ subalgebra~\cite{Slansky}. In its two-dimensional charge plane, a quarter turn $J$ takes an allowed charge $x\ne0$ to another charge of the same particle. The direct and crossed collisions have charges $x+Jx$ and $x-Jx$, so either outcome has greater length,
\begin{equation}
 |x+Jx|=|x-Jx|=\sqrt2\,|x|.
 \label{eq:quarter-turn}
\end{equation}
Repeating the collision forces an unbounded spectrum from any nontrivial starting representation. When the center is trivial, every representation is neutral under it, so this argument supplies the family required in Appendix~\ref{app:density-lattice}.

\paragraph{Finding particles in the interior.}
We normalize long roots to squared length two and write $c(x)=(x,x+2\rho_{\rm W})$ for the quadratic Casimir, where $\rho_{\rm W}$ is half the sum of positive roots. The largest isospin under the principal $\SU(2)$ is $h(\lambda)=\langle\lambda,\rho^\vee\rangle$, with $\rho^\vee$ half the sum of positive coroots~\cite{PrincipalSL2}. This height is comparable to the sum of Dynkin labels. From a half-integral $h\ge9/2$, two copies with charges $h,1/2$ force an integer isospin of at least four in either channel. Its full representation has integral height because roots change principal charges by integers. Starting at integral height $h\ge4$, Sec.~\ref{sec:next} gives an occupied height in $(h,2h]$. Hence particles exist between $s$ and $2s$ for every sufficiently large $s$.

We rotate two highest-weight states independently. The resulting coherent states have mean charges $A,B$ (the expectation values of the generators) and heights $O(H)$~\cite{Perelomov,Heckman}. For $K=A\pm B$ we bring the mean charge into the dominant chamber by group conjugation and denote the result by $K^+$. We show that production concentrates near $K^+$. In an orthonormal Lie algebra basis, let $K_i$ be the components of $K$ and $T_i$ the corresponding total generators. On an output multiplet $\sigma$ they obey
\begin{equation}
 D_K=\sum_i(T_i-K_i)^2\ge\|\sigma-K^+\|^2 ,
 \label{eq:coherent-support}
\end{equation}
since $\sum_i T_i^2=c(\sigma)$ and $\sum_i K_iT_i$ has maximum eigenvalue $(\sigma,K^+)$. The incident coherent state is a product of $O(H)$ fundamental coherent states. In $\langle D_K^k\rangle$ each factor acted on just once has zero centered expectation, giving $O_k(H^k)$. The probability beyond distance $H^{3/4}$ is therefore $O_k(H^{-k/2})$. The positive production operators $W_+=W$, $W_-=W^c$ have trace at most the product $d$ of the incident dimensions by Eq.~\eqref{eq:operator}, with $d$ polynomial in $H$. Taking $k$ large makes the production weight outside both balls $o(1)$, so one ball contains an occupied label.

Starting from a particle of height between $H/16$ and $H/8$, we pass to a limit of $A/H$. If a root vanishes there, we choose a Weyl rotation of a second weight of height between $tH$ and $2tH$ with nonzero projection on that root. Its Weyl orbit spans the charge space. Small fixed $t$ preserves the previous nonzero projections in both $A+B$ and $A-B$. Repeating finitely often gives an occupied $A$ below $H/2$ a distance of order $H$ from every wall.

\paragraph{Counting neighborhoods and resolving their labels.}
We pair this $A$ with a particle of height between $tH$ and $2tH$ and average the two rotations with Haar probability measure. In either channel the incident product state $\Phi$ has weight $p_\sigma=\langle\Phi|W_\pm P_\sigma|\Phi\rangle$ in $\sigma$, where $P_\sigma$ projects onto all copies of that representation. For independent group rotations $g_1,g_2$ the mean squared distance obeys
\begin{equation}
 \int\sum_\sigma p_\sigma\|\sigma-K^+\|^2\,dg_1dg_2\le C_G H .
 \label{eq:integrated-casimir-concentration}
\end{equation}
For one coherent state $v$ of highest weight $\lambda$, the group average of the sum of projectors $|(T_i-\langle T_i\rangle)v\rangle\langle(T_i-\langle T_i\rangle)v|$ is scalar with trace $2(\lambda,\rho_{\rm W})$. The independent rotations of the two factors thus bound the product-state variance operator by $C_G H\mathbf1/d$. Tracing against $W_\pm$ and using Eq.~\eqref{eq:coherent-support} gives the inequality.

As the relative orientation $g$ varies, both dominant representatives of $(A\pm gBg^{-1})/H$ vary in all $r$ directions on a common open set. To first order in $t$ the displacements are the Cartan projections of $\pm gBg^{-1}/H$~\cite{AtiyahConvexity,BerensteinSjamaar}. Their differential has full rank whenever no nonzero Cartan generator commutes with $gBg^{-1}$. Generically every simple-root component is nonzero, since the orbit spans the simple algebra. Full rank persists at small $t$ for both signs, uniformly on a smaller patch along a convergent subsequence of normalized incident weights. On that patch a normalized ball of radius $u$ has preimage of measure $O(u^r)$. By Eq.~\eqref{eq:integrated-casimir-concentration}, the weight beyond $K_0\sqrt H$ from the two predicted outputs accounts for less than half the patch's measure for large fixed $K_0$. The total weight is one at every orientation. Covering the remaining measure thus requires at least a constant times $H^{r/2}$ occupied labels separated by $\sqrt H$, still in the interior below the cutoff.

Around each such label $\lambda$ we vary the weight $\nu$ of a partner $\mu$ of height between $u\sqrt H$ and $2u\sqrt H$ for small fixed $u$. Let $q_\sigma^\pm$ denote the contribution of the multiplet $\sigma$ in Eq.~\eqref{eq:operator} at charge $x_\pm=\lambda\pm\nu$. These contributions sum to one. Summing over positive roots, the squared raising norms give
\begin{equation}
 \sum_{\pm,\sigma}[c(\sigma)-c(x_\pm)]q_\sigma^\pm
 \le 2[c(\mu)-\|\nu\|^2].
 \label{eq:rank-midpoint-casimir}
\end{equation}
Only the second particle can be raised. Any output strictly above $x_\pm$ increases the Casimir by order $H$, whereas the right side is $O(u^2 H)$. Hence one of $x_\pm$ occurs. The convex hull of the Weyl orbit of $\mu$ contains a ball about zero of radius proportional to $u\sqrt H$, uniformly over shapes by compactness. Every point of $\mu$'s root-lattice class in this ball is a weight~\cite{FultonHarris,Manivel,WeylKostant}. At most two choices of $\nu$ give the same label, so each neighborhood contains order $H^{r/2}$ occupied labels. Small $u$ makes these neighborhoods disjoint. Their combined count is at least a constant times $H^r$, proving $\underline\rho>0$. This argument applies also along a sequence of cutoffs approaching the lower limit in Eq.~\eqref{eq:single-seed-positive-density}.

\subsection{From isospin along a root to the full lattice}
\label{app:density-lattice}
For the $314/315$ bound we use an unbounded family neutral under the center. One occupied neutral multiplet of principal isospin at least four generates such a family by the preceding argument, since both channels of a neutral collision remain neutral. This family supplies bosonic partners in the root lattice $Q$. Indeed, each neutral multiplet contains a zero weight. If unbounded neutral particles are fermions, scattering their highest and zero weights forces bosons of unbounded height in either channel. Such partners preserve the other particle's center charge and statistics.

\paragraph{Choosing the direction and size of the partner.}
We show that for each root $\beta$ and large scale $B$ an occupied neutral highest weight approaches $B\beta^+$ to within $o(B)$. We take a closed subsequential limit of neutral highest weights and their Weyl images rescaled by $B$. The height bound above supplies nonzero weights at every scale within a factor of two. Given a limiting charge $A$, we rotate a second copy through angle $\phi$ in the root subgroup of $\beta$. By Eq.~\eqref{eq:coherent-support} the limit contains, up to conjugation, one of
\[
 2[A-(1-\cos(\phi/2))A_\parallel],\qquad
 2\sin(\phi/2) A_\parallel ,
\]
where $A_\parallel$ is the projection along $\beta$. The second lies on the root line. If that output is absent, the first lets us eliminate a coordinate. In type $A$ we rotate the smaller of two opposite-sign eigenvalues to zero. In $B,C,D$ we use $e_i\pm e_j$ for two nonzero entries, and in $D$ a final rotation puts a lone entry on $e_i\pm e_j$. For $E_6,E_7,E_8,F_4,G_2$ we use the full-rank subsystems $A_5+A_1,A_7,D_8,B_4,A_2$, respectively. Rotation in the $E_6$ factor $A_1$ first leaves its root or the $A_5$ component. Boundedly many homogeneous operations thus give arbitrarily small nonzero root radii.

For unequal root lengths in $B_2$, projecting $e_1$ perpendicular to $e_1+e_2$ or the reverse puts both possible outputs on lines of the other length. In $G_2$ we use $(2,-1,-1)$ and $(1,-1,0)$ in either order with $1-\cos(\phi/2)=2/3$. Weyl symmetry supplies every root of each length. Rotating two charges of lengths $x,y$ to right angles in their common root subgroup gives length $\sqrt{x^2+y^2}$ in either channel. The closed set of squared radii is therefore additive and contains arbitrarily small positive numbers, so it contains all positive numbers. The argument holds in every subsequential limit.

\paragraph{Isolating a full-group representation.}
Several full multiplets may contain the same root isospin. We control their contribution for a target $\lambda$ of minimum Dynkin label $s$ of order $H$ and a neutral partner $\mu=B\beta^++o(B)$ with $B^2$ of order $H$. Interior neutral targets exist by the preceding subsection, and their collisions with a fixed particle give interior targets in its class up to conjugation. The largest weight $k\beta$ in $\mu$ has $k/B\to1$ by its weight polytope. Coupling its isospin-$k$ string to the highest string of $\lambda$ gives a root-highest vector of full weight $\nu=\lambda+n\beta$ and root isospin $\langle\lambda,\beta^\vee\rangle/2+n$.

Its total raising norm along $\beta$ vanishes. We set $d_\beta=(\rho_{\rm W},\beta)-\|\beta\|^2/2$. At partner weight $m\beta$, the squared raising norm summed over the other positive roots is
\[
 \tfrac12[c(\mu)-\|\beta\|^2 k(k+1)]-m d_\beta=o(B^2)
 \qquad (|m|\le k).
\]
At target lowering depth $i\le2k$ the corresponding norm squared is $i d_\beta=O(B)$. The triangle inequality gives $o(B^2)$ for the coupled vector. Dividing by the Casimir gap of order $H$ above $\nu$ shows that its squared projection onto higher full-group multiplets tends to zero.

We must also bound the production weights multiplying this error. For a full highest vector $v$ in the tensor product, let $P_{\lambda-\kappa}$ project its target factor onto weight $\lambda-\kappa$, where $\kappa=\sum_i n_i\alpha_i$. The squared norm at depth $j$ is
\[
 U_j=\sum_{\sum_i n_i=j}\|(P_{\lambda-\kappa}\otimes\id)v\|^2 .
\]
Each $n_i=O(B)$ by the partner weight polytope. At depth $j$ the target raising norm squared is $(\lambda+\rho_{\rm W},\kappa)-\|\kappa\|^2/2\ge(c_Gs-O(B))j$, with $c_G>0$. Raising $v$ gives zero, while partner raising operators have norm $O(B)$. Balancing the two contributions gives $jU_j\le T\sum_{\gamma>0}U_{j-{\rm ht}(\gamma)}$, with $T=O(B^2/(c_Gs-O(B)))$, $U_{j<0}=0$, and $\mathrm{ht}(\gamma)$ the sum of simple-root coefficients. Integrating the generating-function inequality yields $\sum_j U_j/U_0\le\exp[T\sum_{\gamma>0}1/\mathrm{ht}(\gamma)]$. Thus projecting onto the highest target weight has a uniformly bounded inverse on its image. By duality each highest multiplicity direction can be tested with a highest target state times a partner vector of bounded norm. The unit sum rule bounds its production eigenvalue uniformly.

Consequently the $o(1)$ projection error remains $o(1)$ in the sum rule. The resulting isospin problem has $a=\langle\lambda,\beta^\vee\rangle/2$ and $b=k$. Choosing $B$ thus realizes every fixed walk time along $\beta$. The direct and crossed weights may initially be different. Averaging the equations for $m$ and $-m$ replaces them by their common mean because the root string of the conjugate partner has the same isospin. A missing full label $\nu$ gives zero in the limiting root weights, so the three-step bound~\eqref{eq:finitegap} and the period tests of Sec.~\ref{sec:spacing} apply.

\paragraph{Counting gaps.}
Equation~\eqref{eq:finitegap} along the simple roots keeps every interior label within bounded distance of an occupied one. Indeed, from a deep occupied $y$ towards a distant $x$ write $x-y=\sum_i d_i\alpha_i$ with $d_i>0$ by positivity of the inverse Cartan matrix. Advancing by one to three along the simple root with least fractional progress stays within bounded distance of the segment and finishes within three steps in each coordinate. For any fixed displacement in $Q$, a sufficiently large neutral partner contains that weight. Equation~\eqref{eq:rank-midpoint-casimir} then requires the midpoint of two gaps at this displacement on either side to be a gap.

We choose an interior origin uniformly and take a common subsequential limit of the probabilities of all finite gap patterns. Translating the origin by a fixed vector of $Q$ changes a vanishing fraction of the sample, so the limit is translation invariant. Almost surely a gap recurs in both directions on every lattice line through it. Indeed, a last gap on a line has probability zero, since its translates are disjoint and equally likely.

Midpoint closure makes consecutive spacings on each such line equal and odd, so reflection about any gap preserves the pattern. Composing two reflections gives invariance under $2L$, with $L$ generated by differences of gaps. For every gap $x$ and $l\in L$, the points $x,x+2l$ are then gaps, so $x+l$ is a gap too. A nonempty gap pattern is thus a single translate of $L$. Recurrence along the simple roots gives finite index $[Q:L]$, the number of labels in a repeating cell. Midpoint closure makes this index odd, and bounded distance to occupied labels excludes $L=Q$.

At least one simple root then has order $d>1$ in $Q/L$, meaning that $d$ is the smallest positive number of steps returning to the same class. This is a permitted gap spacing and hence at least 315. The fraction missing is at most $1/[Q:L]\le1/315$ in every such limiting pattern, including fluctuations of the fraction with $H$. Removing a strip of arbitrarily small relative volume along the walls gives the same bound throughout each populated center class.

\subsection{Comparing two outputs related by a reflection}\label{app:reflection-bounds}
The rank-one bound permits one gap per $315$ labels. To improve it we test a proposed gap in both channels of the \emph{same} collision. Let $x$ be an interior dominant weight direction and $w$ a Weyl transformation with $w^2=1$. Incident charges $(x+wx)/2$ and $(x-wx)/2$ give total charges $x$ and $wx$. These are related by a group transformation, so both channels test the same proposed missing highest weight $x$. We denote the lattice of differences between local gaps by $L$ and its set of positive roots by $T=L\cap\Phi^+$. A step along a root in $T$ preserves the gap pattern. If the incident multiplets occur and the output is missing, the unit graviton weight requires
\begin{equation}
  1\le C_w(x;T)=\sum_{\gamma\in\Phi^+\setminus T}
  \left(\frac{|(wx,\gamma)|}{(x,\gamma)}-1\right)_+ .
  \label{eq:weyl-reflection-cost}
\end{equation}

Here $(u)_+=\max(u,0)$ and $C_w$ bounds the total weight that the remaining representations can supply. For either output the squared norm after raising along $\gamma$ is $\tfrac12(|\langle wx,\gamma^\vee\rangle|-\langle x,\gamma^\vee\rangle)_+$ in units of the overall height. Only one of the two incident vectors can be raised, so the result is still a product state and its production weight is bounded by its squared norm.

To sum these bounds, we divide each raising operator by $\sqrt{\langle Hx,\gamma^\vee\rangle}$ at height $H$. At bounded lowering depth $K$ the squared operators tend to oscillator number operators. Indeed, commuting them through ordered strings of lowering operators gives the oscillator Gram matrix up to $O_K(H^{-1/2})$. Every allowed output differs from the missing label by at least one excitation outside $T$, since sums of roots in $T$ lie in $L$. Thus the sum of the corresponding number operators is at least $1-o_K(1)$ on the allowed states. Above depth $K$, the Casimir excess at depth $d$ is at least $c_x H d$, while the raised products bound the weighted excess by $O_x(H)$. The tail contributes only $O_x(1/K)$. Taking $H\to\infty$ and then $K\to\infty$ gives Eq.~\eqref{eq:weyl-reflection-cost}.

\paragraph{When the incident multiplets are available.}
The comparison rules out two proposed gaps only if both incident multiplets are available. To find such a pair, we vary the missing labels $h,h'$ within small interior boxes with the same gap lattice $L$. Its odd index in the root lattice $Q$ allows every parity in the center class modulo $2Q$. We match $h\equiv wh'\pmod{2Q}$ so the half-sum and half-difference are allowed incident weights, of the original and neutral center classes respectively. A neutral boson paired with a particle of the tested statistics produces the required statistics in both channels.

Shifting the outputs by even vectors of $L$ samples each input on a translate of $L+wL$ modulo any common multiple of the indices. If neither incident gap lattice contains the corresponding Weyl image of $L+wL$, at most one third of the shifts fail at each input, since any proper subgroup of an odd-order quotient has index at least three. We can therefore choose a shift for which both incident multiplets occur. Consequently $C_w<1$ forces an incident gap lattice to contain such an image. This conclusion persists in nearby boxes because one output and one input determine the other output up to a finite Weyl orbit.

A root in $T$ is called tangent. The three-step bound lets us follow a gap pattern backwards along such a root, since three consecutive gaps force the preceding label to be missing too. Repeating this at finite height brings a neighborhood with the same gaps to the first chamber wall it meets. Here a wall is a boundary where a Dynkin label vanishes. In rank two a simple tangent root makes the other simple reflection cost less than one after its tangent term is removed. For a nonsimple tangent in type $A_2$ we follow the highest root to its first wall. In $B_2$ we follow $e_1$ toward $x=y$, or $e_1+e_2$ toward $y=0$. In $G_2$ the sole positive Dynkin label of each nonsimple positive root determines the wall. The wall reflection moves the tangent to an independent root and its cost approaches zero. In all cases $L+wL$ then contains two roots of determinant at most six in $Q$, incompatible with the minimum gap index $315$. Thus pairs of gaps one root apart have vanishing frequency in these interior regions.

This last fact also supplies a charge when the ideal incident weight $z$ approaches a simple wall $j$. For boxes of relative width $\epsilon$, the incident weights have bounded densities at fixed $\epsilon$ by the finite Weyl count above. For almost every missing $z$ the adjacent multiplet $z+\alpha_j$ is therefore occupied. Lowering its highest state once prepares $z$ with squared raising norm $z_j+2=O(\epsilon H+1)$ along that root and zero along the others in its dominant frame. The commutator gives the same excess in the reflected frame. When one ideal raising vanishes on each tested root, the triangle inequality after applying $W^{1/2}$ bounds the extra interference by $O_x(H\sqrt\epsilon)+o(H)$. The normalized cost changes by $O_x(\sqrt\epsilon)+o(1)$. We take the height limit first and then shrink the boxes. Below, we also use this estimate in $\SU(4)$ after establishing the absence of root-separated gaps there.

\subsection{\texorpdfstring{How the occupied fraction reaches $100\%$ in $\SU(3)$}{How the occupied fraction reaches 100 percent in SU(3)}}\label{app:angular-fractions}\label{app:a2-one}
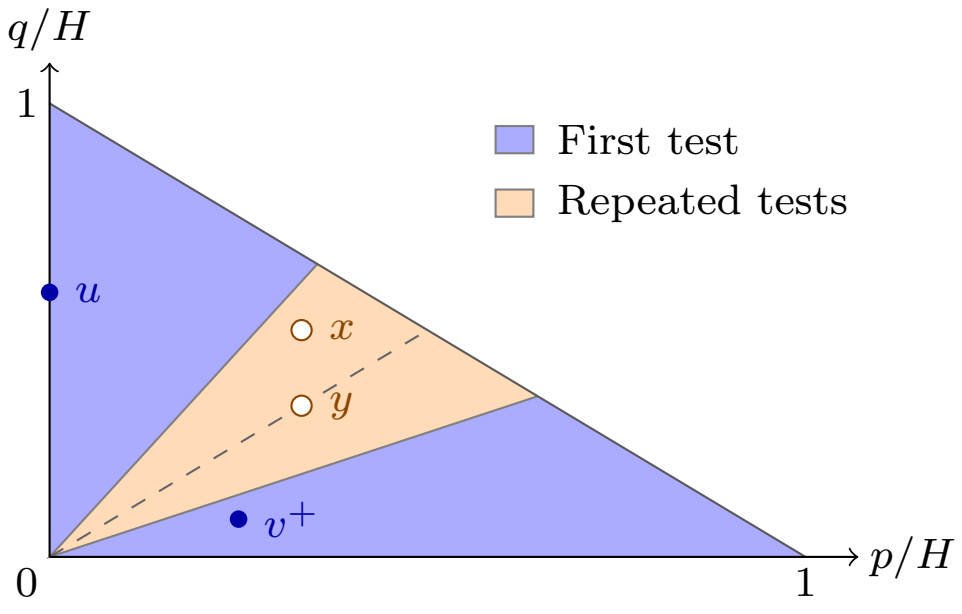
\begin{figure}[tb]
\centering
\begin{tikzpicture}[x=5cm,y=3cm,font=\footnotesize]
  \pgfmathsetmacro{\criticalratio}{(sqrt(7)-1)/3}
  \pgfmathsetmacro{\shortside}{\criticalratio/(1+\criticalratio)}
  \pgfmathsetmacro{\longside}{1/(1+\criticalratio)}
  \fill[blue!33] (0,0)--(1,0)--(0,1)--cycle;
  \fill[orange!28] (0,0)--(\shortside,\longside)--(\longside,\shortside)--cycle;
  \draw[black!50,thin] (\shortside,\longside)--(0,0)--(\longside,\shortside);
  \draw[dashed,black!60,thin] (0,0)--(.5,.5);
  \draw[black!65,thin] (0,1)--(1,0);
  \draw[->] (0,0)--(1.07,0) node[right,inner sep=2pt] {$p/H$};
  \draw[->] (0,0)--(0,1.09) node[above,inner sep=2pt] {$q/H$};
  \fill[blue!65!black] (0,7/12) circle (1.65pt) node[right=1.5pt] {$u$};
  \fill[blue!65!black] (1/4,1/12) circle (1.65pt) node[right=1.5pt] {$v^+$};
  \draw[orange!55!black,fill=white] (1/3,1/2) circle (1.9pt) node[right=2pt] {$x$};
  \draw[orange!55!black,fill=white] (1/3,1/3) circle (1.9pt) node[right=2pt] {$y$};
  \node[below left,inner sep=2pt] at (0,0) {$0$};
  \node[below,inner sep=2pt] at (1,0) {$1$};
  \node[left,inner sep=2pt] at (0,1) {$1$};
  \draw[black!50,thin,fill=blue!33] (.59,.89) rectangle (.64,.95);
  \node[anchor=west,inner sep=0pt] at (.67,.92) {First test};
  \draw[black!50,thin,fill=orange!28] (.59,.75) rectangle (.64,.81);
  \node[anchor=west,inner sep=0pt] at (.67,.78) {Repeated tests};
\end{tikzpicture}
\caption{Two proposed gaps in the $\SU(3)$ charge plane. In units of $H/6$, the proposed gaps $x=(2,3)$ and $y=(2,2)$ can be tested using the incoming multiplets $u=(0,7/2)$ and $v^+=(3/2,1/2)$. The first test fills the blue regions up to a vanishing fraction of gaps. Repeated comparisons cover the orange band.}
\label{fig:ranktwo}
\end{figure}

We first find the regions of Fig.~\ref{fig:ranktwo} where almost every multiplet occurs, then use them to exclude a positive fraction of gaps in the central band. The proof starts whenever neutral bosons have unbounded labels. A particle in the center-neutral $\mathbf{10}$ is sufficient because it is the symmetric cube of the defining representation and contains the traceless weights $(2,-1,-1)$ and $(0,1,-1)$, whose sum and difference both have largest minus smallest coordinate four. Either channel produces a neutral boson of principal isospin at least four, and Sec.~\ref{sec:next} supplies the unbounded sequence.

\paragraph{The outer wedges.}
In Dynkin coordinates $x=(p,q)$ the first simple reflection gives ideal inputs $(0,q+p/2)$ and $(p/2)\alpha_1$. The first has zero leading raising norm on $\alpha_2$ and $\theta=\alpha_1+\alpha_2$ in both frames. For the second, whose dominant representative is $(p/2)\theta$, the one-step correction above costs $pH/2+O(\epsilon H+1)$ on one of those axes, interchanged by crossing. Dividing by the corresponding squared raising norms at the outputs gives, for $r=p/q$,
\begin{equation}
 1\le r+\tfrac r2(1+(1+r)^{-1}).
 \label{eq:asymmetric-cost}
\end{equation}
Interchanging nodes gives the same bound for $1/r$. Only $r_0\le r\le1/r_0$ survives, where $r_0=(\sqrt7-1)/3>1/2$.

\paragraph{The two-output inequality in the End Matter.}
On the subspace of charge $w=(p,q)$ in a multiplet of highest weight $\sigma$, set $N_i=E_i^\dagger E_i$ for the raising operators along the two simple roots and their sum $\theta$. For $p,q\ge0$,
\[
 {\bf1}_{\sigma\ne w}\le\frac{N_1}{p+2}
                         +\frac{N_2+N_\theta}{q+2}.
\]
Indeed the nonzero eigenvalues of $N_1$ are $k(p+k+1)\ge p+2$. On its kernel, $\sigma\ne w$ requires at least one raising along a root involving the second simple root. There $N_2+N_\theta=[c(\sigma)-c(w)]/2\ge q+2$, since $c(p,q)=2(p^2+pq+q^2)/3+2(p+q)$.

In Eq.~\eqref{em:a2-cost} the incident charge $Hu$ is highest in both frames. On the other extremal state only $E_2$ acts. Its squared norm equals the magnitude of the negative second label, $H(A+D-B)/2$ directly and $H(A+B-D)/2$ after crossing and reflection. Since the raised states are products, Eq.~\eqref{eq:operator} bounds their weights by these norms. Dividing by $HB+2$ and $HD+2$ and taking $H\to\infty$ gives Eq.~\eqref{em:a2-cost}.

For example, $x=(2,3)$ and $y=(2,2)$ in Fig.~\ref{fig:ranktwo} give $sy=(-2,4)$, $u=(0,7/2)$ and $v=(2,-1/2)$. Permuting the last two axes gives $v^+=(3/2,1/2)$. Both inputs lie in the blue regions, while the two outputs lie in the central band.

\paragraph{Turning the comparison into a statement about regions.}
We justify the doubling argument in Sec.~\ref{sec:higher-rank}, first for neutral bosons. Suppose a positive fraction of labels is missing along a sequence of heights $H$. At each missing label $(p,q)$ put a point mass $H^{-2}$ at $(p/H,q/H)$. Passing to a subsequence on bounded sets gives a limiting measure dominated by a constant times area. Its support $S$ has positive area. Every fixed neighborhood of a point of $S$ contains order $H^2$ gaps along this sequence.

Let $x=(A,B)$ and $y=(A,D)$ belong to $S$ with $|B-D|<A$. If the right-hand side of Eq.~\eqref{em:a2-cost} is below one, we claim that
\begin{equation}
 v^+=\tfrac12(A+B-D,A-B+D)\in S .
 \label{eq:a2-input}
\end{equation}
Indeed, small boxes about $x,y$ contain order $H^4$ pairs of gaps with matching parities by Appendix~\ref{app:reflection-bounds}. The first incident charge is close to a wall, where almost all labels occur by Eq.~\eqref{eq:asymmetric-cost}. If $v^+$ lay outside $S$, the number of pairs lacking the second incident multiplet would also be $o(H^4)$. Fixing one output and one input determines the other output up to finitely many permutations. Thus some collision would violate Eq.~\eqref{em:a2-cost}. The strict inequality persists for sufficiently small boxes even when the first coordinates differ slightly. The raised norms vary continuously in the ordered charges, and a displacement of relative size $\epsilon$ from the wall changes the bound by $O(\sqrt\epsilon)$.

For $B=D=1$ the right-hand side of Eq.~\eqref{em:a2-cost} is $A$. Thus two output regions near $(A,1)$ with $0<A<1$ force gaps near $(A,A)/2$ if both contain a positive fraction of gaps. For $B=1$, $D=A$ and $1/2<A<1$ the same bound becomes
\begin{equation}
 \frac{2A-1}{2}+\frac{1}{2A}<1 ,
 \label{eq:a2-deficit}
\end{equation}
which forces gaps near $(1,2A-1)/2$ if both $(A,1)$ and $(A,A)$ belong to $S$. To iterate this comparison we need both output regions at the same scale.

We first show that $S$ contains a square about a point of the diagonal. To see this, choose a point $(A,B)$ of area density one in $S$ with $A<B$, interchanging the axes if needed. For two outputs nearby the equal-output bound $A/B<1$ remains strict. Their half-differences $(x-sy)/2$ fill a neighborhood of the central value. Indeed, in the Weyl-invariant metric a sufficiently small ball almost filled by $S$ overlaps its translated reflection in more area than the omitted parts for every sufficiently small shift from coincidence. Ordering the half-differences gives the square about $(A/2,A/2)$. No gap on the diagonal itself has been assumed.

\paragraph{Keeping the scales matched.}
Choose units so that the square is centered at $(1,1)$. At scale $H/2^n$ the same support is $S_n=2^nS$. Write $P_n(\delta)$ for $(1-\delta,1)\in S_n$. For $0<\delta<1$ we obtain
\begin{equation}
 P_n(\delta/2),\ P_{n+1}(\delta/2)
 \quad\Longrightarrow\quad P_{n+2}(\delta).
 \label{eq:a2-doubling}
\end{equation}
In fact, put $A=1-\delta/2$. Two outputs near $(A,1)$ at scale $n$ give $(A,A)\in S_{n+1}$ by Eq.~\eqref{eq:a2-input}. The second premise supplies $(A,1)$ at that same scale. Comparing these points in the opposite order gives $(2A-1,1)\in S_{n+2}$ since
\[
 1-\frac{2A-1}{2}-\frac1{2A}
 =\frac{\delta(1-\delta)}{2(2-\delta)}>0 .
\]

For all sufficiently small $\delta>0$ the square gives $P_0(\delta)$ and, by comparing $(A,1),(A,A)$ inside it, also $P_1(\delta)$. Equation~\eqref{eq:a2-doubling} first propagates this small interval of $\delta$ to every scale. It then doubles the interval every two scales. After finitely many steps $\delta=1/2$ contradicts Eq.~\eqref{eq:asymmetric-cost}.

For any other populated center class and statistics, the neutral bosonic input $v^+$ is now available for almost every pair. The near-wall preparation of the other input preserves statistics. Two outputs near $(A,B)$ with $A<B$ would require $1\le A/B$, and the other reflection covers $A>B$. The diagonal has zero area. The $\mathbf3$ and its conjugate therefore extend the result to all three classes.

\paragraph{Small initial representations.}\phantomsection\label{app:exceptions}
For $\mathrm{PSU}(3)$ the allowed labels have $p-q=0\bmod 3$. The principal isospin $p+q$ reaches four except for $\mathbf1,\mathbf8,\mathbf{10},\overline{\mathbf{10}}$. We have already treated the last two. For $\SU(3)$ we check the 32 conjugation-closed subsets with $p+q\le3$ containing the singlet. For every pair of available weights $u,v$, at least one of $u+v,u-v$ must occur by Eq.~\eqref{eq:operator}. Only the singlet and two nontrivial lists survive this test (\texttt{DensityChecks.py}).

Both lists solve the full color equation. For $\{\mathbf1,\mathbf3,\bar{\mathbf3}\}$, $2P_{\bar{\mathbf3}}$ in $\mathbf3\otimes\mathbf3$ is identity minus swap, and crossing $3P_{\mathbf1}$ gives swap. For $\{\mathbf1,\mathbf8\}$ the operator $W=(5P_{8_s}+3P_{8_a})/2$ on two adjoints satisfies $W+W^{\Gamma_2}=\id$~\cite{HaberSUN}. Here $s,a$ denote the symmetric and antisymmetric copies, and $\Gamma_2$ transposes the second color index. In particular, the two representations $\mathbf3,\mathbf8$ can each occur in a finite list, but no finite list contains both.

\section{Two root directions in one \texorpdfstring{$\SU(4)$}{SU(4)} collision}\label{app:type-a-reflection}

For $\SU(4)$ we improve the universal bound in two ways. We show that a repeating pattern needs at least 1925 labels per gap, and we rule out a positive fraction of gaps over most of the diagram of Dynkin labels. The first argument uses two walks in the same collision. The second compares several preparations of the same incident particles.

The $\mathbf6$ is the antisymmetric square of the defining $\mathbf4$. In $\mathbf6\otimes\mathbf6$ the trace, antisymmetric and symmetric traceless projectors have weights $s,v,t$, respectively. Equating the three products of Kronecker deltas as in Eq.~\eqref{eq:one-example} gives $v+t=1$ and $s=5v-2$. Since $s\ge0$, $v\ge2/5$ forces the adjoint $\mathbf{15}$, a center-neutral boson. Equation~\eqref{eq:quarter-turn} now supplies the unbounded neutral family. The $\mathbf4,\mathbf6$ and their conjugates cover the other three center charges.

\subsection{Why the two walks are needed}\label{app:joint-index}

Write a highest weight as four ordered eigenvalues $x_i$ of sum zero. The consecutive differences are the Dynkin labels $(a,b,c)$. In a local pattern from Appendix~\ref{app:density-lattice}, the lattice $L$ of differences between gaps divides the root lattice $Q$ into $m=[Q:L]$ classes, one of which is missing.

We first exclude a root $e_i-e_j$ in $L$. Such a root would put two gaps one root apart. Among patterns occurring with positive frequency and containing a root, take one of smallest index. Group $i,j$ together if $e_i-e_j\in L$. By Appendix~\ref{app:reflection-bounds}, a permutation $w$ changing these blocks with $C_w<1$ would force a pattern containing $L+wL$, of smaller index and still containing a root.

For a block split by another block we follow its shortest spanning root to a wall, where the intervening transposition has vanishing cost. For contiguous blocks we bring entries close to their block means. With two blocks a boundary transposition has vanishing cost. With three blocks the means are $(A,A,B,C)$ or $(A,B,B,C)$ up to reversal. For $u=A-B$, $v=B-C$ the tests $(23),(13)(24)$ or $(12),(34)$, respectively, give $u/v$ and $v/u$. One is below one except on a set of zero volume.

The six root steps have nontrivial orders dividing $m$. The periods left open below 1925 by Appendix~\ref{app:composite-periods} are
\[
\begin{gathered}
315,\ 945,\ 1155,\ 1365,\ 1485,\\
1575,\ 1683,\ 1755,\ 1785,\ 1881 .
\end{gathered}
\]
Every candidate $m<1925$ is on this list, since odd multiples in this range of the listed periods are themselves listed. If all six steps have order $m$, the quotient is cyclic. Since each difference generates the group, the four residues $[e_i-e_4]$ would have to be distinct modulo three, where there are only three classes. Only $945$ and $1575$ have proper divisors on the list. At $1575$, or at $945$ with all orders $315$, each difference must generate the same cyclic factor of order nine, giving the same contradiction. Indeed the part of order a power of three is then $\mathbb Z/9$ or $\mathbb Z/9\times\mathbb Z/3$, respectively.

This leaves a cyclic cell of size $945$ with steps of orders $945$ and $315$. Either step separately passes the one-dimensional tests.

\subsection{Combining the two directions}\label{app:joint-walk}

Our aim is to use a single partner to set the times $t_\gamma$ along the roots $\gamma=e_i-e_j$, $i<j$, independently. For a large incident weight $\lambda_H\sim Hx$ in the interior put $x_\gamma=x_i-x_j$. We choose a Hermitian matrix $Y$ with zero diagonal and $|Y_{ij}|^2=x_\gamma t_\gamma$. For generic $Y$ its ordered eigenvalues lie in the interior. The bounded-distance result of Appendix~\ref{app:density-lattice} supplies an occupied neutral partner within $O(1)$ of $\sqrt H$ times these eigenvalues.

We rotate the partner's highest state to have mean charge $\sqrt H Y+o(\sqrt H)$ and zero diagonal, then project onto each fixed weight $m$ and normalize to obtain $b_m$. Here $m$ denotes a charge vector, distinct from the cell size above. The raising operators act as
\[
 H^{-1/2} E_\gamma b_m=\zeta_\gamma b_{m+\gamma}+o(1),
\qquad |\zeta_\gamma|^2=x_\gamma t_\gamma .
\]
To see why projection preserves the leading term, take generic $Y$ and write the rotated state as a product of $O(\sqrt H)$ fundamental factors. Their weight differences generate $Q$, so the only maximum of the characteristic function in modulus on the dual torus is at zero. Fourier inversion about the zero mean gives probability $\sim cH^{-3/4}$ at each fixed $m$. Splitting the product in two, the centered generator on one half has norm $O(H^{1/4})$ and the other half has maximal weight probability $O(H^{-3/4})$. The relative error after projection is therefore $O(H^{-1/4})$. We can then let individual walk times tend to zero by continuity.

As in Appendix~\ref{app:partner-scale}, take a common subsequence at fixed $m$ and fixed nonnegative root combination $\kappa$. Write $C(m,\kappa)$ for the limiting direct contribution from $\lambda_H+m+\kappa$. Only the partner can be raised. Summing the squared raising norms and using the Casimir difference gives
\[
 (x,\kappa)C(m,\kappa)
 =\sum_{\gamma>0}x_\gamma t_\gamma
 C(m+\gamma,\kappa-\gamma).
\]
Iteration gives independent Poisson steps with means $t_\gamma$, since $\sum n_\gamma x_\gamma=(x,\kappa)$ when $\sum n_\gamma\gamma=\kappa$. The Casimir bound controls the tail above depth $K$ by $O(1/K)$. Write $P$ for the resulting average and $u_\pm$ for the two lists of weights. The sum rule reads $(Pu_+)(m)+(Pu_-)(-m)=1$. Averaging it at $m$ and $-m$ gives the common list $(u_++u_-)/2$ without assuming equal particle and antiparticle couplings. Averaging this list in each class of $Q/L$ gives $v$.

In the remaining cyclic cell take steps $1$ and $3p$ with $p$ coprime to 315 and times $t,s$. We choose the occupied origin so that the gap is at 189. The two shifts commute, so Eq.~\eqref{eq:ring-walk} now reads
\[
 v+e^{t(S^{-1}-S)+s(S^{-3p}-S^{3p})}Rv=\mathbf e .
\]
The weights can change with $s,t$, but their sum is always $945/2$. Compactness therefore preserves feasibility at limiting phases. Replacing a primitive 315th root by its $p$th power preserves every integer relation, so the attainable phases are independent of $p$.
Tuning $t,s$ lets the combined phases repeat every 35 modes, although neither step alone permits the chosen phases. Interference isolates the sites $27r$, making 189 site 7 on the smaller ring. The congruence checks and the 35 inequalities of the form following Eq.~\eqref{ds:phase} give
\[
 v_{189}\ge \frac{35}{2}\frac{3732131}{10^9}>0 .
\]
This excludes the last cell below 1925. We give both phase lists and check the inequalities in the ancillary code.

\subsection{Where gaps can still occur}\label{app:two-raises}

We next strengthen the reflection test of Appendix~\ref{app:reflection-bounds}. For a swap $(ij)$ and each $k\ne i,j$ let $R_k$ be the larger of $|x_i-x_k|,|x_j-x_k|$ divided by the smaller. Varying the color of one particle by up to two raising and lowering steps bounds the contribution of this pair by
\[
 g_2(R)=\begin{cases}
 (R-1)(5R+3)/(8R),&17R\le25,\\
 (R-1)(61R+19)/(84R),&17R\ge25 .
 \end{cases}
\]
For two interchanged roots with coordinates $X<Y$, set $R=Y/X$, $q=(R-1)/(R+1)$ and $d=q^{-1}-q$. We raise the incident color $i$ times along one root and lower it $j$ times along the other, $0\le i,j\le2$. Crossing interchanges the indices, so the mean weights satisfy $F_{ij}+F_{ji}=1$.

Projecting onto zero excitations of the second root leaves the occupation number $N$ of the first. Write $E_j$ for the resulting weighted sum at $j$ lowerings, multiplied by $(1+q)^j$. The ladder norms give the moment equations $E_j[P_i]+E_i[P_j]=1$, where
\[
 P_0=1,\quad P_1=dN-q,\quad
 P_2=d^2\binom N2-2qdN+q^2.
\]
Indeed, the projection uses $\sum_k(-1)^k\binom nk={\bf1}_{n=0}$ on the second occupation $n$. On each index the corresponding change of basis has entries $\binom ik(1+q)^k(-q)^{i-k}$ and preserves constants. With $M=E_1[1]$, the two channels contribute $2E_0[N]=(2+q-2M)/d$. The inequalities $\binom N2\ge kN-k(k+1)/2$ for $k=1,2,3,4$ give $M\ge\min(q/4,1/21)$ for $0<q\le2/5$. The file checks the five polynomial intervals in this last step. Substitution yields $g_2$ above. We need only $R<7/3$, since the bound already exceeds one at $7/3$.

Wherever $\sum_{k\ne i,j}g_2(R_k)<1$, the other multiplets cannot reproduce the graviton pole. We also test reversal of the four eigenvalues. Its incident labels are $(0,|a-c|/2,0)$ and $((a+c)/2,b,(a+c)/2)$. We require the second to pass a swap test and apply $g_2$ to the ratios of $a,c$ and of $a+b,b+c$ for the reversal.

Let $f$ be the fraction of $a+b+c=1$ covered by these tests. Each ratio of linear forms is bounded by its vertex extrema on a triangle. Subdividing into four equal triangles ten times and counting only cells certified throughout gives
\begin{equation}
 f\ge\frac{988527}{4^{10}},\qquad
 \underline\rho\ge 1-\frac{1-f}{1925}>99.997\%.
 \label{eq:volume-density}
\end{equation}
A finer subdivision gives $f\ge1037757766609/4^{20}$ and a bound above $99.99708\%$. We reproduce this finer count with \texttt{python3 DensityChecks.py -{}-deep}, which also requires a C++17 compiler with 128-bit integer support.

\section{The remaining bounds in Table~\ref{tab:one-seed-density}}\label{app:remaining}

Each repeating pattern in Appendix~\ref{app:density-lattice} omits one label per cell of index $m=[Q:L]$. We improve the bound by increasing the minimum index and restricting the directions in which each index can occur. We check the root lists, inequalities and volumes below in the ancillary code.

\subsection{\texorpdfstring{$G_2$}{G2}}\label{app:rank-two-table}
The six positive roots in simple-root coordinates are
\[
 (1,0),(0,1),(1,1),(2,1),(3,1),(3,2).
\]
None can belong to $L$ by Appendix~\ref{app:reflection-bounds}. These roots meet every line through zero modulo 3 and modulo 5. Thus if $p=3$ or 5 divides $m$, the kernel of a quotient onto $\mathbb Z/p$ contains a root. Its period must divide $m/p$. Testing these divisors against the allowed periods, including 58 further exclusions checked in the file, gives $m\ge4725$.

A reflection interchanges two root coordinates $X<Y$. Raising the incident color in one channel lowers it in the other, with squared overlap $(Y-X)/(2Y)$ on the lowered total state. Retaining this contribution in both channels replaces $z=Y/X-1$ in Eq.~\eqref{eq:weyl-reflection-cost} by $g(z)=z-z^2/[4(1+z)]$. For the ratio $r$ of short to long Dynkin labels, a gap requires
\[
 g(r)+g\big(\tfrac r{r+3}\big)\ge1,\qquad
 g\big(\tfrac3r\big)+g\big(\tfrac1{r+1}\big)\ge1 .
\]
In the uniform coordinate $r/(1+r)$ the allowed interval has length below $0.301919$. Thus the missing fraction is below $0.301919/4725$.

The principal isospin of $(p,q)$ is $3p+5q$. Only $\mathbf1,\mathbf7$ can avoid growth. For two $\mathbf7$'s the seven-dimensional cross product~\cite{BaezOctonions} gives $W=(7P_{\mathbf1}+6P_{\mathbf7})/2$. Indeed the norm identity fixes the symmetric part of the contraction, and the alternating four-form cancels between $W$ and $W^{\Gamma_2}$. Thus $W+W^{\Gamma_2}=\id$.

\paragraph{Counting the nine exceptions.}\phantomsection\label{app:nine}
The quarter turn of Appendix~\ref{app:one-seed-positive-density} leaves three simple Lie algebras. By Appendices~\ref{app:sharp} and~\ref{app:a2-one} and the $G_2$ test above, only the following nontrivial starting representations admit finite lists,
\[
 \begin{array}{c|l}
 \mathfrak{su}(2) & j=\tfrac12,1,\tfrac32,2,3\\
 \mathfrak{su}(3) & \mathbf3,\bar{\mathbf3},\mathbf8\\
 \mathfrak g_2 & \mathbf7 .
 \end{array}
\]
The Standard Model uses $j=\tfrac12,1$ and all three color entries, counting antiparticles. Although $\mathbf3$ and $\mathbf8$ each allow a finite spectrum on their own, together they force an unbounded spectrum of color representations (Appendix~\ref{app:a2-one}).

\subsection{\texorpdfstring{$F_4$ and $E_8$}{F4 and E8}}\label{app:exceptional-table}
Both groups have trivial center, so any nontrivial representation starts the iteration by Eq.~\eqref{eq:quarter-turn}. To rule out $m=315$, we note that every nonzero root step would then have order 315. Projecting the cyclic quotient onto $\mathbb Z/3$ therefore detects exactly the roots outside $L$.

We represent this character by a coweight modulo three and move it into the fundamental affine alcove~\cite{BourbakiRoots}. Its nonnegative simple-root values $n_i$ satisfy $\sum_i a_i n_i\le3$, where $\theta=\sum_i a_i\alpha_i$ is the highest root. If equality holds, the root $-\theta$ and the zero nodes give a full-rank tangent subsystem of small index, impossible at index 315. Since each $a_i\ge2$, the only supports are the single nodes $1,4$ for $F_4$ and $1,8$ for $E_8$ in Bourbaki numbering.

As in Appendix~\ref{app:reflection-bounds}, we transport a gap pattern along its tangent roots. If their span is not generated by simple roots, we choose a positive tangent root of least height outside the span of the tangent simple roots. A positive Dynkin label can occur only at a nontangent node, since reflection at a tangent node would shorten the root. Moving backwards to the first such wall gives a reflection of vanishing cost that enlarges $L$, contradicting the minimum index. Otherwise we can move toward the face where the tangent simple labels vanish.

For $F_4$ the simple reflection at node 1 or 4 has only one positive contribution in Eq.~\eqref{eq:weyl-reflection-cost}, from $\gamma=(1,3,4,2)$ or $(1,2,3,1)$, respectively. In each case $(x,\alpha_i)/(x,\gamma)<1$. At node 8 of $E_8$ the same argument uses $\gamma=\theta-\alpha_8$. At node 1, reflection in $\theta$ changes the tangent hyperplane but cannot increase the absolute coefficient of $\alpha_1$ for each nontangent root. This coefficient changes by an even integer, so magnitude one stays one and magnitude two cannot increase. The cost tends to zero. These tests exclude index 315, giving $\underline\rho\ge944/945$ for both groups.

At index 945 in $E_8$, the allowed nonzero root orders are 315 and 945. Both are divisible by five, so reduction modulo five again detects precisely the nontangent roots. The additional supports are $\{2\},\{3\},\{6\},\{7\},\{1,8\}$. For Dynkin labels $x_i$ we test the common region $x_i<c_i(x_4+x_5)$ for $i=2,3,6,7,1$ with $c_i=0.216,0.120,0.158,0.254,0.154$, respectively. The file checks that each reflection sum is below one there. Inclusion--exclusion gives a volume fraction $p_0>0.01042$ in which the next possible index is at least 1155. Hence
\[
 \underline\rho\ge1-\frac1{945}
 +p_0\left(\frac1{945}-\frac1{1155}\right)>99.89438\%.
\]

All entries of Table~\ref{tab:one-seed-density} extend to $D=4$ under either forward condition of Sec.~\ref{sec:four-d} for every pair used.

\end{document}